\documentclass{article}
\usepackage{arxiv}
\usepackage[utf8]{inputenc}
\usepackage[T1]{fontenc}
\usepackage{amsmath,amsfonts,amssymb}
\usepackage{booktabs}
\usepackage{longtable}
\usepackage{placeins}
\usepackage{multirow}
\usepackage{graphicx}
\usepackage{xcolor}
\usepackage{microtype}
\usepackage[numbers,sort&compress]{natbib}
\usepackage{hyperref}
\usepackage{cleveref}

\title{Loocas: a skillful small looped neural network\\for global weather forecasting}
\author{Zhanxiang Hua\thanks{Corresponding author: \href{mailto:zxhua@mit.edu}{\texttt{zxhua@mit.edu}}}\\
	Center for Sustainability Science and Strategy\\ Massachusetts Institute of Technology \\ Cambridge, MA, USA
	\And
	Chengqian Ma\\
	Independent Researcher}
\date{}
\renewcommand{\headeright}{Preprint}
\renewcommand{\shorttitle}{Loocas: a skillful small looped neural network for global weather forecasting}
\hypersetup{pdftitle={Loocas: a skillful small looped neural network for global weather forecasting}, colorlinks=true, linkcolor=blue!50!black, citecolor=blue!50!black, urlcolor=blue!50!black}

\begin{document}
\maketitle

\begin{abstract}
A numerical weather model forecasts the atmosphere by applying the same equations again and again. Learned transformer weather models have mostly taken another path to skill: they stack more layers, each with its own weights, and have grown from hundreds of millions to billions of parameters. We ask whether a learned model can also gain depth by reuse. In every forecast step, Loocas passes the state of the atmosphere four times through the same few blocks: two Transformer blocks that connect all places on the globe, and two convolutional blocks that refine the fine detail. It thus predicts 69 variables on a global 1.4$^\circ$ grid with only \textbf{9.9 million} parameters. In controlled experiments, training the loop with a fixed number of passes gives 3 to 5\% lower errors than drawing the number at random, as some language models do. At equal size, the looped model is also about 2\% more accurate than one without shared weights. Letting the loop also work at the full resolution of the grid lowers the error by a further 6\% without additional parameters. The loop also offers a natural place for uncertainty: one small noise layer, with 0.7\% of the parameters, acts in every pass and turns the deterministic forecast into an ensemble. On WeatherBench~2 for the year 2020, the 50-member ensemble has a lower CRPS than the operational IFS-ENS for \textbf{96\%} of the evaluated variables and lead times from day 1 to 10, and its CRPS is about 5\% lower on average. The deterministic forecast has a lower RMSE than IFS-HRES for \textbf{all} of these variables and lead times. For the Atlantic hurricanes of 2020, the track errors of the ensemble are 16 to 32\% smaller than those of IFS-ENS during the first three days. Loocas lies on the Pareto frontier of size, speed and skill: every model in our comparison that is more accurate is also larger and slower. It computes \textbf{50 ten-day forecasts in 23 seconds} on one Nvidia A100 GPU, or in \textbf{12 seconds} with our custom inference engine. Project page: \url{https://zhanxianghua.github.io/loocas/}.
\end{abstract}
\keywords{weather forecasting \and looped neural network \and ensemble forecasts \and weight sharing}

\section{Introduction}

\begin{figure}[t]
\centering
\includegraphics[width=\linewidth]{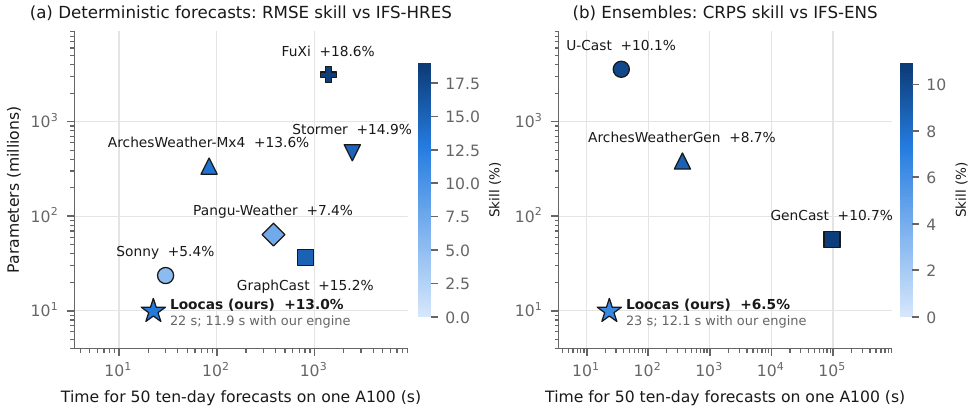}
\caption{Size, speed and skill of learned global weather models. Color and numbers show the mean skill in 2020 over days 1 to 10 and eight variables (Z500, T850, Q700, U850, V850, T2m, U10, MSLP; FuXi without Q700). \textbf{(a)}~Lower RMSE than IFS-HRES. \textbf{(b)}~Lower CRPS than IFS-ENS. Time is for 50 ten-day forecasts on one A100 with 80\,GB, each model at its fastest batch size. The gray note gives the time of the same Loocas model in our own inference engine (\cref{sec:engine}). Many of these models have a finer grid than ours. Two ensembles with better CRPS than Loocas are not shown: Sonny-ENS \citep{cheon2026sonnyens}, whose weights are not public, and NeuralGCM-ENS \citep{kochkov2024neuralgcm}, a hybrid of similar size that contains a numerical solver. \Cref{tab:speed} lists all numbers.}
\label{fig:frontier}
\end{figure}

To forecast next week's weather, a numerical model takes a great many small steps. The ECMWF Integrated Forecasting System (IFS) \citep{ecmwf2020ifs}, for example, moves the atmosphere forward by a few minutes at a time, so a ten-day forecast needs more than a thousand steps. Every step solves the same governing equations at every point of the globe, so the length of the computation does not add to the number of equations. Learned weather models work differently. They too call one network repeatedly to move forward in time, but within each call the state passes through a deep stack of layers, each with its own weights, so that more depth means more parameters. The learned models that we compare with Loocas hold between 24 million and 3.6 billion of them (\cref{fig:frontier}), and many are more accurate than the best physics-based forecasts \citep{bi2023pangu,lam2023graphcast,chen2023fuxi}. What remains unclear is how much of this size the forecast needs, and how much is the price of never using a weight twice within a step.

A looped model makes this question testable. It sends its state several times through the same few blocks, so that depth comes from repetition, as in a numerical solver \citep{dehghani2019universal}. The analogy has limits, since a pass of the loop refines an internal state and does not advance the weather by a fixed time. Still, the principle is the same: one operator, used many times. Loops have recently attracted attention in language modeling \citep{geiping2025huginn,saunshi2025looped,zhu2025ouro}, but little is known about how they behave on physical forecasts, how they should be trained, or how many passes they need.

Reuse is also attractive for a practical reason. Small errors in today's analysis grow until they dominate the forecast, so forecast centers do not run one forecast but an ensemble, a set of forecasts that together show which outcomes are likely. Each member costs a full forecast. Learned ensembles now match or beat the leading physics-based one, IFS-ENS, but usually at a high price: diffusion models call a large network many times per step \citep{price2025gencast,couairon2024arches}, and models that need only a single call can have hundreds of millions of parameters \citep{cachay2026ucast}. A loop offers a compact alternative, because one small source of noise inside it acts in every pass.

We put these ideas together in Loocas, a global model with 9.9 million parameters whose loop refines the atmosphere at two resolutions, with two Transformer blocks on coarse tokens and two convolutional blocks on the full grid. With our own inference engine, it computes a 50-member ensemble for 14 days in 8.8 seconds on an H100 GPU and in 63 seconds on an Nvidia V100 from 2017 (\cref{sec:engine}). Skillful ensembles thus come within reach of groups without a powerful computer.

This paper makes three contributions:
\begin{itemize}
\item We present a looped weather model that outperforms the operational IFS and has only 9.9 million parameters. Averaged over the globe and 19 variables, the CRPS of its ensemble is 3 to 7\% lower than that of IFS-ENS at every lead time from 1 to 10 days, and its deterministic forecast is more accurate than IFS-HRES for all 19 evaluated variables on each of these days. It is both the smallest and the fastest model in our comparison (\cref{fig:frontier,fig:design}).
\item We find that a looped weather model should be trained with a fixed number of passes, which is 3 to 5\% more accurate than the random number used in language models. More than four or five passes bring little at any model size or lead time that we tested, and at equal size sharing weights is about 2\% better than not sharing them. What helps more is where the loop works: a second state at full resolution lowers the error by about 6\% at the same number of parameters (\cref{sec:loop}).
\item We introduce a noise layer that turns a looped model into an ensemble. A single small layer acts in every pass, its noise has the same spatial scale everywhere on the globe, and its strength depends on the pass, the step length and the current state of the atmosphere. It adds only 0.07 million parameters, while the ensemble keeps a realistic spread and sharp members (\cref{sec:noise}).
\end{itemize}

\section{Related work}

\paragraph{Learned weather models.} Pangu-Weather \citep{bi2023pangu}, GraphCast \citep{lam2023graphcast}, FuXi \citep{chen2023fuxi} and Stormer \citep{nguyen2023stormer} provide a deterministic forecast. More recent models such as ArchesWeather \citep{couairon2024arches} and Sonny \citep{cheon2026sonny} also aim at low cost and run on a 1.5$^\circ$ grid. For ensembles, GenCast \citep{price2025gencast} and ArchesWeatherGen \citep{couairon2024arches} sample with diffusion or flow models. A second group, to which Loocas belongs, trains directly on the continuous ranked probability score (CRPS) and needs only one network call per step \citep{lang2024aifscrps,alet2025fgn,cachay2026ucast,cheon2026sonnyens}.

\paragraph{Noise injection.} Models trained on the CRPS differ in how they introduce randomness. FGN \citep{alet2025fgn} feeds one global noise vector to all layers, while stochastic decomposition layers (SDL) \citep{schreck2025sdl} add noise at three levels of a decoder. Hyan \citep{liu2026hyan} mixes noise on the sphere into its layers through a gate that depends on the current state, which makes it the closest relative of our noise layer. \Cref{tab:noise} compares SDL, Hyan and Loocas.

\paragraph{Looped Transformers.} The Universal Transformer \citep{dehghani2019universal} introduced the repeated use of one layer. Huginn \citep{geiping2025huginn} is a language model built around a loop, in which a few blocks read the input, a shared group of blocks is repeated, and a few blocks write the output. Its number of repetitions is drawn at random for every training batch, so that a user can later choose how much computation to spend on an answer. We take up this training idea and test whether it suits weather. Other work adapts shared weights slightly in each pass \citep{bae2025relaxed}, feeds the input again at every pass \citep{ouyang2026loopback}, or connects the output to all passes \citep{zhao2026loopres}, and we use versions of all three. Chen and Deng \citep{chen2026where} loop a Transformer on geospatial tasks that include regional temperature. Loops are not limited to attention: Looped ConvNeXt \citep{yang2026loopedconvnext} repeats convolutional blocks \citep{liu2022convnext} for image recognition and is more accurate than looped Transformers of the same size. We combine both kinds of blocks in one loop. Our task also differs, since we address global forecasts of many variables, which are chained over many steps and extended to ensembles.

\section{Looped neural network}
\label{sec:model}

\subsection{Task and data}
Let $x_t$ be the state of the atmosphere at time $t$, given by 69 variables on a $128\times256$ grid (1.4$^\circ$). These are temperature, geopotential, humidity and two wind components on 13 pressure levels, together with 2\,m temperature, 10\,m wind and sea-level pressure. A network $F_\theta$ with weights $\theta$ predicts the normalized change over the next $\delta=12$ or 24 hours,
\begin{equation}
x_{t+\delta} = x_t + \mu_\delta + \sigma_\delta \odot F_\theta(x_t,\; x_t - x_{t-\delta},\; \delta,\; \varepsilon),
\end{equation}
where $\mu_\delta$ and $\sigma_\delta$ are the mean and standard deviation of such changes for each variable, $\odot$ is the elementwise product, and $\varepsilon$ stands for all random numbers used in the step (\cref{sec:noise}). Each draw of $\varepsilon$ gives one ensemble member, and without noise the network gives the deterministic forecast. The states are normalized before they enter the network, which also receives the sunlight during the step, the orography and a land--sea mask. To reach longer lead times, the result is fed back as the next input. We use 12-hour steps up to day~4, where short steps are more accurate, and 24-hour steps after that, which limits how often the model is applied to its own output. A ten-day forecast thus takes 14 steps.

We use ERA5 \citep{hersbach2020era5} from WeatherBench~2 \citep{rasp2024weatherbench}. The years 1979--2018 serve for training and 2019 for all choices, while 2020 is reserved for the final evaluation and no choice was based on it.

\subsection{Loop structure}

\begin{figure}[t]
\centering
\includegraphics[width=\linewidth]{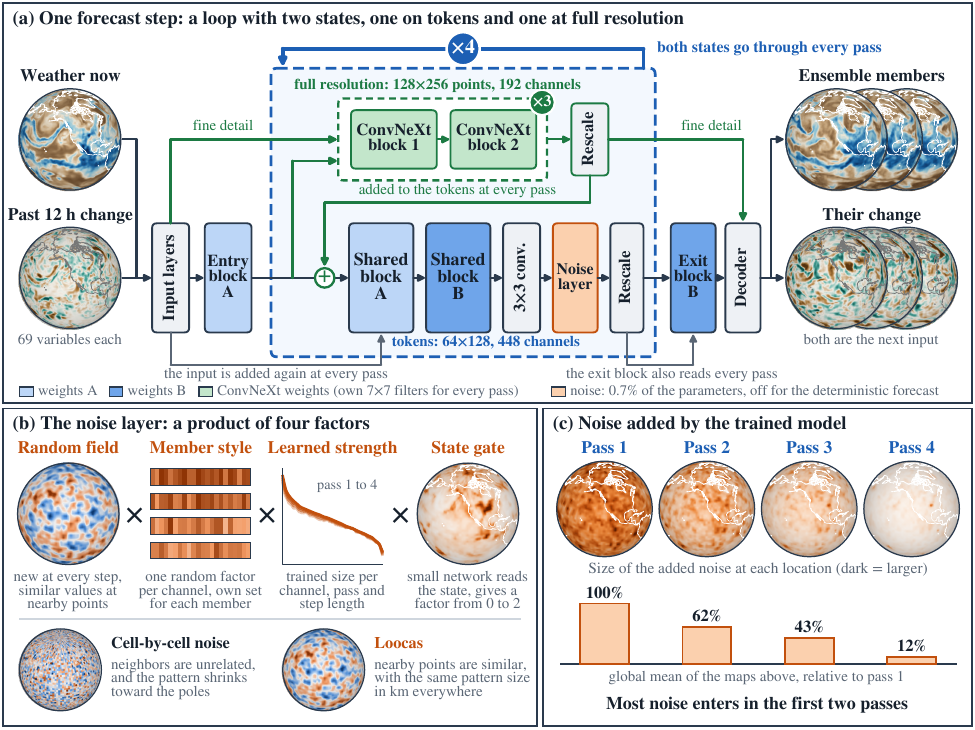}
\caption{How Loocas works. \textbf{(a)}~The loop refines two states in each of its four passes. Two ConvNeXt blocks work on every grid cell (green), and two Transformer blocks, A and B, work on tokens of $2\times2$ cells (blue). Blocks A and B are also used once each before and after the loop. The model predicts the change of the weather over one step, which is added to the current state. The new state and its change are the input of the next step. The globes show humidity at 700\,hPa and its change (green: more humid, brown: drier). On the left are the state at the start and its change over the past 12 hours, and on the right three ensemble members at day~5 and their change over the last step of 24 hours. \textbf{(b)}~The noise added at each pass is the product of a random field on the sphere, random factors for each member (rows: four members, columns: channels), a trained strength (lines: channels sorted by strength, one line per pass) and a gate that depends on the current state. The lower row compares the random field with noise drawn independently in every grid cell, as for example in SDL \citep{schreck2025sdl}. \textbf{(c)}~The size of the noise that the trained model adds at each pass. Apart from the cell-by-cell example, all globes and curves come from the trained ensemble model in the forecast started on 25~June 2021, 00\,UTC. Panels (b) and (c) show the first member at the first step, with the gate of the second pass.}
\label{fig:design}
\end{figure}

\Cref{fig:design} shows one forecast step. Its core is a loop that refines two states of the atmosphere side by side. The first state, $z$, consists of 8,192 tokens, one for each patch of $2\times2$ grid cells and each a vector of $d=448$ numbers. On these tokens, attention can relate any two places on the globe. The second state, $u$, holds 192 channels in every cell of the $128\times256$ grid, so that detail between neighboring cells is not lost in the patches. Attention over all of these cells would be 16 times as expensive, and we use convolutions there instead.

A convolutional input layer at full resolution provides the first state $u_0$. The patch embedding of the input, followed by an entry block, provides $z_0$. The loop then makes $K=4$ passes, and each pass begins at full resolution:
\begin{equation}
u_{r+1} = \operatorname{norm}\big(\Psi_r(u_r + P_\uparrow z_r)\big), \qquad \hat z_r = z_r + P_\downarrow u_{r+1}, \qquad r = 0,\dots,K-1 .
\label{eq:grid}
\end{equation}
Here $u_r$ and $z_r$ are the states before the pass with index $r$, so that $r=0$ corresponds to pass~1 in \cref{fig:design}. The learned linear map $P_\uparrow$ spreads each token over its four cells, and $P_\downarrow$ gathers four cells into a token. The operator $\Psi_r$ runs two ConvNeXt blocks \citep{liu2022convnext} three times in turn. Such a block applies a $7\times7$ filter to each channel, normalizes the result and mixes the channels with two linear layers. The function $\operatorname{norm}$ divides each token or cell by its root mean square, so that the states can neither explode nor vanish.

The updated tokens $\hat z_r$ then pass through the Transformer part:
\begin{equation}
z_{r+1} = \operatorname{norm}\big(\Phi_{r}(\hat z_r + g_r\odot e) + \eta_r\big) .
\label{eq:loop}
\end{equation}
The operator $\Phi_r$ consists of two Transformer blocks with global attention, A and B, followed by a light $3\times3$ convolution through which neighboring tokens exchange information. The input features $e$, a learned linear map of the embedded and normalized input, are added again at every pass through a learned gate $g_r\in(-1,1)^d$, which keeps the state tied to the observed weather. In practice, $g_r\odot e$ is a sum of two such terms, one for wind, pressure and geopotential and one for temperature, humidity and sunlight. The last term, $\eta_r$, is the noise described in \cref{sec:noise}, and it is zero for the deterministic forecast.

After the loop, a small attention layer lets the output draw on the tokens of all passes, and an exit block and a convolutional decoder produce the forecast. The decoder also receives the final state $u_K$, which carries the fine detail. The entry block uses the weights of block A and the exit block those of block B. One step therefore makes $2K+2=10$ calls of Transformer blocks and $6K=24$ calls of ConvNeXt blocks, but stores only two blocks of each kind:
\begin{equation}
\text{parameters} = P_\text{io} + 2\,P_\text{T} + 2\,P_\text{C}, \qquad \text{computation} \approx C_\text{io} + (2K+2)\,C_\text{T} + 6K\,C_\text{C} ,
\end{equation}
where $P_\text{T}$ and $C_\text{T}$ are the parameters and the computation of one Transformer block, $P_\text{C}$ and $C_\text{C}$ those of one ConvNeXt block, and $P_\text{io}$ and $C_\text{io}$ those of everything else. Looping thus saves parameters but not computation, and a looped model takes as long to run as an ordinary model with the same number of blocks of the same width. \Cref{app:network} describes all layers in detail and lists their sizes.

\subsection{Pass-specific weights}
\label{sec:passes}
Using exactly the same weights in every pass would be needlessly rigid. We therefore let each pass adapt the shared weights a little, as a smooth function of its depth in the loop. The depth $\tau_r$ of pass $r$ and four interpolation weights $w_m$ are
\begin{equation}
\tau_r = 1 - e^{-(r+1)/6}, \qquad
w_m(\tau) = \frac{\exp\!\big(-12\,(\tau-c_m)^2\big)}{\sum_{n=1}^{4}\exp\!\big(-12\,(\tau-c_n)^2\big)}, \qquad m=1,\dots,4 ,
\label{eq:depth}
\end{equation}
where the fixed centers $c_1,\dots,c_4$ are spaced evenly from 0.15 to 0.92. The depth grows from 0.15 in the first pass toward 1, and the weights $w_m$, which sum to one, express how close $\tau$ is to each center. Every quantity that depends on the pass is stored in four learned versions and averaged with these weights. This applies to the gate $g_r$, to a vector that tells the blocks which pass they are in, and to a low-rank correction \citep{hu2022lora,bae2025relaxed} of every weight matrix $W$ of the two blocks:
\begin{equation}
W_r = W + \frac{1}{\sqrt{\rho}}\, U(\tau_r)\,V(\tau_r), \qquad U(\tau) = \sum_{m=1}^{4} w_m(\tau)\,U_m, \qquad V(\tau) = \sum_{m=1}^{4} w_m(\tau)\,V_m .
\label{eq:lora}
\end{equation}
While $W$ is shared by all passes, $W_r$ is the matrix that pass $r$ actually uses. For a matrix of size $d_\text{out}\times d_\text{in}$, the learned factors $U_m$ and $V_m$ have sizes $d_\text{out}\times\rho$ and $\rho\times d_\text{in}$, with rank $\rho=8$. The $U_m$ start at zero, so that all passes are equal at the beginning of training. The corrections account for 0.4 of the 9.9 million parameters. In the trained model, they change the matrices that produce queries, keys and values by 7 to 9\% in the first pass and by 12 to 14\% in the last, measured by the Frobenius norm. The ConvNeXt blocks need no such correction. Their channel mixing is shared by all passes, and each pass has its own $7\times7$ filters, which cost only 9,408 parameters per block and pass.

To limit drift, attention in later passes also keeps a link to the first pass \citep{zhu2026molt}. The attention keys $k_r$ and values $v_r$ that a block computes in pass $r$ are blended with those it computed in the first pass, $k_0$ and $v_0$:
\begin{equation}
\tilde{k}_r = (1-\beta^k_r)\,k_r + \beta^k_r\,k_0, \qquad \tilde{v}_r = (1-\beta^v_r)\,v_r + \beta^v_r\,v_0, \qquad \beta^{\bullet}_r = \operatorname{sigmoid}\Big(\sum_{m=1}^{4} w_m(\tau_r)\,b^{\bullet}_m\Big).
\label{eq:anchor}
\end{equation}
The block then attends with $\tilde{k}_r$ and $\tilde{v}_r$. The shares $\beta^k_r$ and $\beta^v_r$ taken from the first pass follow from learned numbers $b^k_m$ and $b^v_m$ of each block, where $\bullet$ stands for $k$ or $v$. In the trained model, these shares are 5 to 14\% for the keys and 2 to 3\% for the values. Neither $\tau_r$ nor $w_m$ depends on the total number of passes $K$, so the Transformer part can be run for any number of passes. The complete model always uses $K=4$, because it has one set of filters for each pass.

\section{Loop training strategy}
\label{sec:loop}

A looped model leaves one choice open that ordinary models do not have, namely the number of passes $K$. It can be fixed, or it can be drawn at random during training so that it can be chosen later. This section examines how to draw $K$ in training, how many passes are useful, and whether sharing weights is better than spending the same parameters on separate blocks. We ran these experiments with our first version of Loocas, which has the token state only and therefore contains no ConvNeXt blocks. It has 9.9 million parameters as well, and we call it the attention-only version. What we learned from it led to the final model, as \cref{sec:grid} explains.

\subsection{Controlled comparison}

\paragraph{Setup.} We train small and large copies of the attention-only version from scratch. Every run uses the same data in the same order for two epochs (3,650 updates, one-step forecasts), and only the tested choice changes. We compare three rules for $K$. The first always uses the same $K$, and the second draws every $K$ from 2 to 10 with equal probability. The third is similar to Huginn and draws $K = \min(10, \max(2, 1+n))$, where $n$ is a Poisson random number whose rate is itself random with mean 5. This Poisson rule favors middle values over extremes and uses 5.8 passes on average.

We vary the width to obtain models with 2.7, 5.3, 9.9 and 20 million parameters. For comparison, we also train two networks that make the same ten block calls without sharing weights, one with the same width (27.9 million parameters) and one with about the same size (9.7 million). We summarize each run in one number, the score
\begin{equation}
\text{score} = \frac{1}{19\cdot 3}\sum_{v}\;\sum_{t\in\{1,3,5\}} \frac{\text{RMSE}_{v,t}}{\text{RMSE}^{\text{HRES}}_{v,t}} ,
\label{eq:score}
\end{equation}
where $\text{RMSE}_{v,t}$ is the error of the run for variable $v$ at a lead time of $t$ days, measured on 128 forecasts of 2019, and $\text{RMSE}^{\text{HRES}}_{v,t}$ is the error of IFS-HRES in 2020. The sum runs over the 19 variables of \cref{sec:results}. Lower is better, and a score of 1 means that the errors are on average as large as those of IFS-HRES. We define the best $K$ of a run as the smallest one within 0.5\% of its lowest score, a rule that we fixed before scoring any run.

\begin{figure}[t]
\centering
\includegraphics[width=\linewidth]{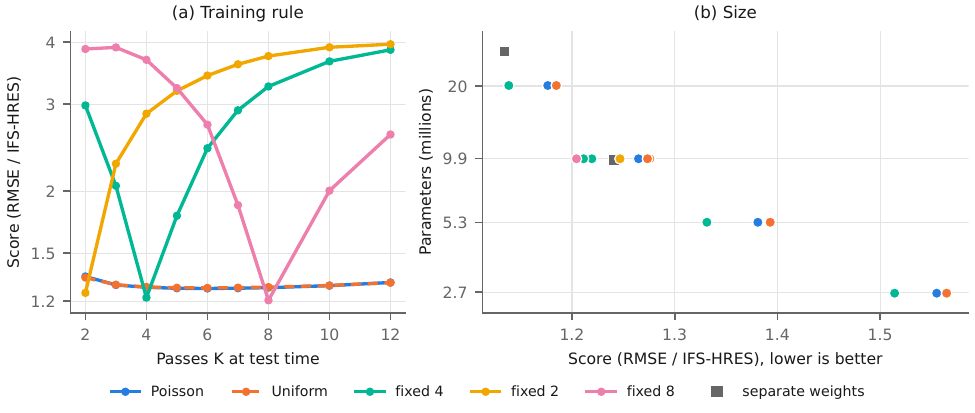}
\caption{The loop study. \textbf{(a)}~Score (\cref{eq:score}) against the number of passes at test time, for models of 9.9 million parameters that differ in how $K$ was drawn in training. \textbf{(b)}~Size of every run against its score, so that better runs lie further left; squares are networks without shared weights. Colors have the same meaning in both panels, except that the fixed model with 2.7 million parameters uses $K=5$.}
\label{fig:loop}
\end{figure}

\begin{table}[t]
\centering
\caption{The loop study in numbers. The first column shows the mark of each run in \cref{fig:loop}b. The score is the RMSE divided by that of IFS-HRES, averaged over 19 variables and days 1, 3 and 5 (\cref{eq:score}); lower is better. ``Best $K$'' is the smallest $K$ within 0.5\% of the lowest score. The score is taken at the training $K$ for fixed models and at the best of $K=2$ to 10 for random ones. Block calls are the mean per training update.}
\label{tab:loop}
\small
\begin{tabular}{crlcccc}
\toprule
 & Parameters (M) & $K$ in training & Seed & Best $K$ & Block calls & Score \\
\midrule
\textcolor[HTML]{00B894}{\raisebox{-.2ex}{\scalebox{1.6}{$\bullet$}}} & 2.7 & fixed 5 & 42 & 5 & 12 & 1.514\\
\textcolor[HTML]{257DE0}{\raisebox{-.2ex}{\scalebox{1.6}{$\bullet$}}} & 2.7 & Poisson & 42 & 5 & 13.6 & 1.555\\
\textcolor[HTML]{F47230}{\raisebox{-.2ex}{\scalebox{1.6}{$\bullet$}}} & 2.7 & Uniform & 42 & 5 & 14.0 & 1.565\\
\midrule
\textcolor[HTML]{00B894}{\raisebox{-.2ex}{\scalebox{1.6}{$\bullet$}}} & 5.3 & fixed 4 & 42 & 4 & 10 & 1.331\\
\textcolor[HTML]{257DE0}{\raisebox{-.2ex}{\scalebox{1.6}{$\bullet$}}} & 5.3 & Poisson & 42 & 4 & 13.6 & 1.381\\
\textcolor[HTML]{F47230}{\raisebox{-.2ex}{\scalebox{1.6}{$\bullet$}}} & 5.3 & Uniform & 42 & 4 & 14.0 & 1.393\\
\midrule
\textcolor[HTML]{F2A600}{\raisebox{-.2ex}{\scalebox{1.6}{$\bullet$}}} & 9.9 & fixed 2 & 42 & 2 & 6 & 1.247\\
\textcolor[HTML]{00B894}{\raisebox{-.2ex}{\scalebox{1.6}{$\bullet$}}} & 9.9 & fixed 4 & 42 & 4 & 10 & 1.219\\
\textcolor[HTML]{00B894}{\raisebox{-.2ex}{\scalebox{1.6}{$\bullet$}}} & 9.9 & fixed 4 & 43 & 4 & 10 & 1.211\\
\textcolor[HTML]{EE7FAC}{\raisebox{-.2ex}{\scalebox{1.6}{$\bullet$}}} & 9.9 & fixed 8 & 42 & 8 & 18 & 1.204\\
\textcolor[HTML]{257DE0}{\raisebox{-.2ex}{\scalebox{1.6}{$\bullet$}}} & 9.9 & Poisson & 42 & 5 & 13.6 & 1.273\\
\textcolor[HTML]{257DE0}{\raisebox{-.2ex}{\scalebox{1.6}{$\bullet$}}} & 9.9 & Poisson & 43 & 4 & 13.6 & 1.265\\
\textcolor[HTML]{F47230}{\raisebox{-.2ex}{\scalebox{1.6}{$\bullet$}}} & 9.9 & Uniform & 42 & 4 & 14.0 & 1.276\\
\textcolor[HTML]{F47230}{\raisebox{-.2ex}{\scalebox{1.6}{$\bullet$}}} & 9.9 & Uniform & 43 & 4 & 14.0 & 1.274\\
\midrule
\textcolor[HTML]{00B894}{\raisebox{-.2ex}{\scalebox{1.6}{$\bullet$}}} & 20.1 & fixed 4 & 42 & 4 & 10 & 1.138\\
\textcolor[HTML]{257DE0}{\raisebox{-.2ex}{\scalebox{1.6}{$\bullet$}}} & 20.1 & Poisson & 42 & 4 & 13.6 & 1.176\\
\textcolor[HTML]{F47230}{\raisebox{-.2ex}{\scalebox{1.6}{$\bullet$}}} & 20.1 & Uniform & 42 & 4 & 14.0 & 1.185\\
\midrule
\textcolor[HTML]{666666}{$\blacksquare$} & 9.7 & none (10 blocks) & 42 & -- & 10 & 1.241\\
\midrule
\textcolor[HTML]{666666}{$\blacksquare$} & 27.9 & none (10 blocks) & 42 & -- & 10 & 1.134\\
\bottomrule
\end{tabular}
\end{table}

\paragraph{Fixed or random $K$.} At 9.9 million parameters, the two runs trained at $K=4$ have a mean score of 1.215 (\cref{tab:loop}). Models trained with the Poisson rule are 4.8\% worse at four passes and still 4.4\% worse at the number of passes that suits them best. The two random rules are much closer to each other, as the uniform rule is 0.3 to 0.9\% worse than the Poisson rule in all five pairs of runs. Two runs that differ only in their random seed are up to 0.7\% apart, so the advantage of a fixed $K$ is well beyond this variation. It also holds at the other sizes, where it lies between 2.7 and 3.7\%. In return, a random rule produces a model that can be run with any $K$ from 3 to 10, whereas a model trained at four passes is about 45\% worse with one pass more and about 70\% worse with one pass less (\cref{fig:loop}a).

\paragraph{Number of passes.} Models trained with random $K$ gain little beyond four passes. The best $K$ is 4 or 5 for every size from 2.7 to 20 million parameters, and even the lowest score at any $K$ is at most 0.7\% below the score at $K=4$. Lead time does not change this picture, since extra passes improve the error by no more than about 1\% at any lead time from 1 to 10 days. Models that were trained at a fixed $K$ tell a similar story with a small difference. Going from two to four passes lowers the score by 2.5\%, and going from four to eight lowers it by another 0.9\% while the number of block calls grows from 10 to 18. More passes therefore still help a model that is trained to use them, but the return falls quickly. As there is only one run with eight passes, this last gain is hardly larger than the difference between two seeds.

\paragraph{Shared or separate weights.} At about the same size and with the same ten block calls, the network without shared weights is 2.1\% worse than the looped model, because it has to spread its parameters over ten narrow blocks. If the blocks keep their full width, separate weights are 6.7\% better, but the network then has 27.9 million parameters. A looped model with 20.1 million parameters comes within 0.4\% of it. Sharing weights is thus a good way to spend a small number of parameters, although it does not replace them, and width helps more than additional passes.

\paragraph{Training cost.} A fixed $K=4$ needs 10 block calls per update, against 13.6 on average for the Poisson rule, and thus saves about 26\% of the block computation.

\begin{figure}[t]
\centering
\includegraphics[width=\linewidth]{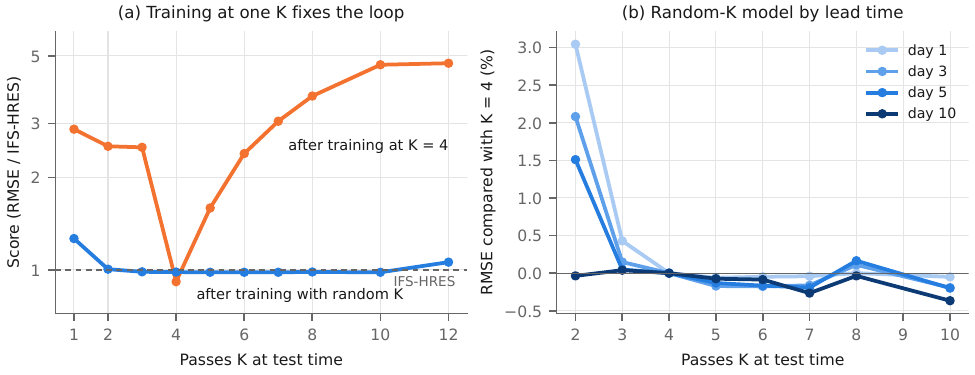}
\caption{The fully trained attention-only version, run with other numbers of passes, on 128 forecasts of 2019. \textbf{(a)}~Score (\cref{eq:score}) after 150,000 updates with random $K$, and after further training at $K=4$. \textbf{(b)}~The random-$K$ model by lead time. Values below zero are better than $K=4$.}
\label{fig:passes}
\end{figure}

\paragraph{After full training.} The attention-only version was also trained in full, first for 150,000 updates with the Poisson rule and then further at $K=4$, and it shows both sides of the choice (\cref{fig:passes}). The model trained with random $K$ works with any $K$ from 3 to 10, and all values from 5 to 10 change the RMSE by at most 0.4\% at lead times of 1 to 10 days. After further training at $K=4$, the score at four passes improved from 0.983 to 0.915, partly because this training also included forecasts of several days, but one additional pass now raises the error by 74\%. For an operational forecast this is no loss, because $K$ never changes.

We therefore use $K=4$, although the evidence from random $K$ has a caveat. A model trained in this way must give the same answer after 3 passes as after 10, so it may simply learn to finish early. Only models trained at a larger fixed $K$ can tell this apart from a real limit, and in our study eight fixed passes were 0.9\% better than four at 1.8 times the number of block calls. We regard $K=4$ as a balance between cost and skill and not as a proven optimum.

\subsection{From tokens to full resolution}
\label{sec:grid}

The loop study leaves us with a question. More passes bring little and more width costs parameters, so where should additional computation go if the model is to stay below 10 million parameters? The attention-only version pointed to an answer. It was weakest for wind and temperature at 500\,hPa on the first day, and its loop never saw anything finer than a patch of $2\times2$ cells. Convolutions are a natural way to add such detail. They are cheap in parameters, and Looped ConvNeXt \citep{yang2026loopedconvnext} had just shown that they profit from repetition too.

\begin{table}[t]
\centering
\caption{Convolutions in the loop, compared at $K=4$ and with fewer than 10 million parameters in the setup of \cref{tab:loop}. Computation is given in billions of multiplications and additions (GMAC) per forecast step. The rows for attention only and for Loocas are means of two seeds, which differ by 0.7\% and 0.2\%; the other two rows are single runs.}
\label{tab:variants}
\small
\begin{tabular}{lrrrr}
\toprule
Blocks in the loop & Parameters (M) & GMAC & Score & Change\\
\midrule
Attention only & 9.9 & 816 & 1.215 & \\
Convolutions in place of Transformer block B & 9.3 & 742 & 1.184 & $-2.6\%$\\
Convolutions at full resolution in addition (Loocas) & 9.9 & 1,078 & \textbf{1.144} & $\mathbf{-5.8\%}$\\
Both changes & 9.8 & 1,005 & 1.156 & $-4.9\%$\\
\bottomrule
\end{tabular}
\end{table}

We compared three variants in the setup of the loop study (\cref{tab:variants}). The first replaces Transformer block B by two ConvNeXt blocks on the tokens, which run three times per pass. The second keeps both Transformer blocks and adds the full-resolution state of \cref{eq:grid}. To pay for it, the rank of the corrections in \cref{eq:lora} falls from 28 to 8 and the embeddings of depth and step length become narrower, so that the total stays at 9.9 million. The third combines both changes. All three beat the attention-only version by more than the 1.5\% that we had required in advance, but the gains do not add up, and the second variant alone is best. With a score of 1.144 it nearly matches the attention-only model with 20.1 million parameters (1.138), at half the size and with 32\% more computation than the attention-only version of equal size. The place where the loop works thus mattered more than how often it runs.

This variant is the final Loocas. The advantage remained in longer training, where its validation score after 80,000 updates was 4.8\% lower than that of the attention-only version after 150,000. Part of this gain comes from the fixed $K$, since the attention-only version was trained with random $K$ at this stage.

\section{Ensemble generation}
\label{sec:noise}

\subsection{Noise layer}
A loop offers a natural place for randomness, because one small layer can act at every pass. We start from SDL \citep{schreck2025sdl}, which multiplies a random field, a member style and a learned strength, and adapt these factors to the sphere and to the loop. The noise added at pass $r$ is
\begin{equation}
\eta_r = \underbrace{\alpha\,\sqrt{\tfrac{\delta}{24\,\text{h}}}}_{\text{overall size}} \cdot \underbrace{L\,Q_r}_{\text{random field}} \odot \underbrace{S(\zeta)}_{\text{member style}} \odot \underbrace{M(\tau_r,\delta)}_{\text{strength}} \odot \underbrace{\big(1+\tanh G(\tilde z_r)\big)}_{\text{gate}} ,
\label{eq:noise}
\end{equation}
where the constant $\alpha=0.235$ is taken from SDL. The factor $\sqrt{\delta/24\,\text{h}}$ by itself lets the variance grow in proportion to the step length $\delta$, as in a random walk; the learned strength $M$ can adjust this.

The \emph{random field} $L\,Q_r$ gives the noise its spatial pattern. In every step we draw three independent sets $R_1,R_2,R_3$ of 32 Gaussian random fields on the sphere, whose power at spherical wavenumber $\ell$ is proportional to $(\ell(\ell+1)+18^2)^{-2}$. The fields are purely random and are not derived from past or forecast weather. Their only structure is that nearby points receive similar values: the correlation between two points falls to one half at a distance of 480\,km, which is about three grid cells at the equator, and to 0.2 at 890\,km. This holds everywhere on the globe. In SDL, by contrast, every grid cell receives its own independent number. Neighboring cells are then unrelated, and because the cells of a latitude--longitude grid become narrow toward the poles, the noise has a different physical scale at each latitude. Each pass uses its own mixture $Q_r=\sum_{j=1}^{3}\pi_j(\tau_r)\,R_j$ with learned positive weights $\pi_j$ that sum to one, and a learned matrix $L$ maps the 32 fields to the $d$ channels of a token. The \emph{member style} $S(\zeta)$ makes the members differ in which channels are disturbed most: $\zeta$ is a Gaussian random vector of 64 numbers, drawn for each member and step, and the learned linear map $S$ turns it into one factor per channel.

The \emph{strength} sets how much noise enters at which pass. It is $M(\tau_r,\delta)=\sum_{m=1}^{4} w_m(\tau_r)\,a_m + \frac{\delta}{24\,\text{h}}\,a'$, where $w_m$ are the interpolation weights of \cref{eq:depth} and the learned vectors $a_m$ and $a'$ hold one number per channel. These vectors start at zero, so that ensemble training begins exactly at the trained deterministic forecast. The \emph{state gate}, finally, lets the noise depend on the weather of the moment. A small network $G$ with 16 hidden units reads the state just before the noise is added, $\tilde z_r=\Phi_r(\hat z_r+g_r\odot e)$, and scales the noise at each token by a factor between 0 and 2.

A second layer of the same form, with a finer random field (correlation one half at 135\,km, about one grid cell), acts once per step on the full-resolution input of the decoder. The random numbers $\varepsilon$ of a step are thus the fields and style vectors of both layers, which together have 66,800 parameters.

\paragraph{Noise by pass.} Nothing in the design tells the loop when to add noise. In the forecast of \cref{fig:design}c, the trained model adds most of it in the first pass and only 12\% as much in the last. The learned strength falls by only 7\% over the four passes, so the decrease comes mainly from the gate, whose average drops from 1.28 in the first pass to 0.07 in the last. The model appears to perturb the state early and to use the remaining passes to work out the consequences, although we examined only one forecast step and cannot claim that this holds in general.

\begin{table}[t]
\centering
\caption{How noise enters three models. The count for Hyan is its gates (0.35M) plus its noise projection (13.99M).}
\label{tab:noise}
\small
\begin{tabular}{llll}
\toprule
& SDL \citep{schreck2025sdl} & Hyan \citep{liu2026hyan} & Loocas\\
\midrule
Random field & independent in each cell & on the sphere, flat spectrum & on the sphere, correlated over 480\,km\\
Where it enters & three decoder levels & backbone layers & every pass of the loop, and the decoder\\
Weights & separate per level & separate gates per layer & shared by all passes\\
Strength depends on & channel, member & channel, state & channel, member, state, pass, step length\\
Added parameters & -- & 14.3M of 100M & 0.07M of 9.9M\\
\bottomrule
\end{tabular}
\end{table}

\subsection{Ablation of the noise layer}
\label{sec:ablation}
We arrived at \cref{eq:noise} by simplifying a larger design. The first version of the layer contained four ideas, and we tested each of them by training the ensemble with and without it. These tests used the attention-only version, and the final model takes over the result unchanged. We now define the four parts and state what replaced them in the test. The index $n$ counts forecast steps, and $E^{(n)}$ denotes random fields that are drawn anew at step $n$.

\paragraph{Smooth field.} The random fields are correlated in space, so that a disturbance covers several neighboring cells. In the test, we replaced them with independent numbers in every cell, as in SDL. For two points $p$ and $q$ at a distance $|p-q|$, the covariance of the noise changes as
\begin{equation}
\operatorname{Cov}\big(R_j(p),R_j(q)\big) = c(|p-q|) \quad\longrightarrow\quad
\operatorname{Cov}\big(R_j(p),R_j(q)\big) = \begin{cases}1 & p=q\\ 0 & p\neq q ,\end{cases}
\end{equation}
where $c$ is a smooth function that falls from 1 at distance zero toward 0. The variance is the same in both cases, and only the relation between neighbors is lost.

\paragraph{State gate.} The gate multiplies the noise at each token by a factor that a small network computes from the current state. Without it, the noise has the same expected size everywhere and in all weather:
\begin{equation}
1+\tanh G(\tilde z_r) \quad\longrightarrow\quad 1 .
\end{equation}

\paragraph{Memory.} Forecast errors persist from one step to the next, which suggests that the noise should persist as well. The first design therefore carried part of the noise over, in the same way as the stochastic schemes of numerical models, and each member kept its style vector $\zeta$ for the whole forecast. Without memory, all random numbers are new at every step:
\begin{equation}
R_j^{(n)} = \rho_j\,R_j^{(n-1)} + \sqrt{1-\rho_j^2}\;E_j^{(n)} \quad\longrightarrow\quad R_j^{(n)} = E_j^{(n)} .
\end{equation}
The number $\rho_j\in(0,1)$, learned separately for each of the 32 fields in a set and starting at 0.6, is the correlation between the noise of successive steps, and the factor $\sqrt{1-\rho_j^2}$ holds the variance constant.

\paragraph{Three scales.} Errors also occur at many spatial scales. In the first design, the three sets of fields in the mixture $Q_r=\sum_j\pi_j(\tau_r)R_j$ therefore had different sizes, with correlations that fall to one half at 1,740, 480 and 280\,km. Since the weights $\pi_j$ depend on the pass, the loop could disturb large patterns in one pass and small ones in another. In the test, all three sets have the middle scale:
\begin{equation}
(1740,\;480,\;280)\,\text{km} \quad\longrightarrow\quad (480,\;480,\;480)\,\text{km} .
\end{equation}

\begin{table}[t]
\centering
\caption{Ablation of the noise layer: change of the CRPS when a part is replaced. A positive number means that the forecast becomes worse without the part. Mean of 19 variables, 64 forecasts in 2019, 16 members. $\pm$ is the standard error over forecasts; there is one training run per row, so differences near 0.3\% may be chance.}
\label{tab:ablation}
\small
\begin{tabular}{lllrrl}
\toprule
& & & \multicolumn{2}{c}{Change of CRPS (\%)} & \\
\cmidrule(lr){4-5}
Part & With the part & Without the part & Days 1--5 & Days 6--10 & Decision\\
\midrule
Smooth field & nearby cells similar & cells independent$^\dagger$ & $+1.1\pm0.2$ & $+1.5\pm0.3$ & keep\\
State gate & size depends on the state & same size in all weather & $+0.6\pm0.1$ & $+0.7\pm0.3$ & keep\\
Memory & noise persists between steps & new noise at every step & $-0.1\pm0.1$ & $+0.2\pm0.2$ & remove\\
Three scales & 1,740, 480 and 280\,km & 480\,km only & $-0.3\pm0.1$ & $-0.6\pm0.2$ & remove\\
\bottomrule
\multicolumn{6}{l}{\footnotesize $^\dagger$ Short test with 600 updates. The other rows use 8,000 updates.}
\end{tabular}
\end{table}

\paragraph{Outcome.} The smooth field and the memory were tested in the first design, which has all four parts. The scales were tested after the memory had been removed, and the gate was tested in the final layer. We kept a part only if replacing it made the CRPS or RMSE more than 0.3\% worse or clearly harmed the spread. These decisions were made on seven headline variables, and the 19 variables in \cref{tab:ablation} lead to the same ones.

Smooth noise matters most. With independent numbers in every cell, the ratio of spread to error falls from 1.11 to 0.75 on days 1 to 5, so the members differ too little. A likely reason is that disturbances of single cells largely cancel when attention and convolutions average over many tokens, whereas a disturbance of several hundred kilometers survives and grows with the flow. The gate helps by a smaller but consistent amount, and its value became visible only in the longer test. Memory made no measurable difference. One explanation is that the forecast itself carries the disturbance forward, because each step starts from the disturbed state of the previous one, so additional persistence in the noise is redundant. A single scale was slightly better than three, possibly because the network can build other scales from it within the loop. We did not test these explanations separately. The final layer is therefore simpler than our first design and at least as good.

\subsection{Training stages}
\label{sec:training}

\begin{table}[t]
\centering
\caption{Training stages. One epoch covers the 29,200 start times of 1979--2018. The deterministic forecast model is the result of stage 3. The ensemble starts from a slightly earlier point of the same stage.}
\label{tab:stages}
\small
\begin{tabular}{llllrr}
\toprule
& Stage & Trained weights & Forecast length & Updates & Epochs\\
\midrule
1 & Base & all & one step & 80,000 & 44\\
2 & Fine-tuning & all & one step & 54,750 & 30\\
3 & Rollout & all & 3, then 6 days & 4,104 & 2.2\\
\midrule
4 & Noise layers & noise layers & one step & 1,000 & 0.3\\
5 & Ensemble & all & one step & 15,000 & 4.1\\
6 & Ensemble rollout & all & 2, growing to 5 days & 8,000 & 1.1\\
\bottomrule
\end{tabular}
\end{table}

Training first builds an accurate deterministic forecast and then turns it into an ensemble (\cref{tab:stages}). We use Muon \citep{liu2025muon} for the matrices inside the Transformer and AdamW for all other weights, on four A100 GPUs. \Cref{app:training} lists the settings and loss weights of every stage.

\paragraph{Deterministic forecast.} Training on long forecasts often improves day~5 at the expense of day~1. In stages 2 and 3 we therefore divide the RMSE of each variable at each lead time by its value at the start of the stage, so that a gain of 1\% counts the same everywhere. The first two days and the wind and temperature at 500\,hPa receive extra weight, because the attention-only version was weakest there. Since a squared error also rewards blurry forecasts \citep{subich2025double}, stage 3 adds a penalty when the strength of waves between 400 and 4,000\,km differs from that in ERA5. The longer stage 3 runs, the lower the error at long lead times and the smoother the forecast. We therefore ended it early, at a point that we chose on 2019 as a balance between the two.

\paragraph{Ensemble.} We train with $N=4$ members in two pairs, where the members of a pair receive opposite noise fields. The usual fair CRPS \citep{ferro2014fair} assumes independent members. Because paired members lie further apart than independent ones, it would reward too much spread, and we therefore leave pairs out of the spread term:
\begin{equation}
\mathcal{L}_\text{CRPS} = \frac{1}{N}\sum_{i=1}^{N} |f_i - y| \;-\; \frac{1}{2N(N-2)}\sum_{(i,j)\,\text{not paired}} |f_i - f_j| .
\end{equation}
Here $f_i$ is the forecast of member $i$ for one variable in one grid cell, $y$ is the value in ERA5, and the second sum runs over ordered pairs $i\neq j$ from different pairs of members. The loss is averaged over variables and, weighted by area, over cells. We add an energy score of $3\times3$ patches, which keeps neighboring cells consistent, and a CRPS on wave amplitudes, which keeps members as sharp as ERA5. In the test, all members are independent.

\paragraph{Training length.} We did not tune the length of training. A second cycle of 50,000 updates in stage 1 lowered the validation score by a further 0.8\% before it became flat, and we left it out. A longer schedule may therefore reach a slightly better skill.

\subsection{Inference engine}
\label{sec:engine}

A looped model is attractive for a fast implementation, because the same few operations are repeated many times. In its plain form, however, the pass-specific weights cause extra work: every pass first computes its weight matrices from \cref{eq:lora}, its gates and its conditioning, and then applies many small operations that each read and write the full state. We therefore wrote an inference engine that computes the same forecast with less work. It rests on three ideas. First, everything that depends only on the pass and the step length is computed once, before the forecast starts, and merged into the weights, so that a pass consists of plain matrix products. Second, neighboring small operations are joined into single GPU kernels, and the two most expensive parts, attention and the convolutions at full resolution, have kernels of their own. Third, a complete forecast step is recorded once and then replayed on the GPU without the overhead of Python. \Cref{app:engine} gives the details.

\begin{table}[t]
\centering
\caption{Time in seconds on four generations of GPUs, for the plain PyTorch model and for our engine. All forecasts include noise. The 50 members are computed in batches of 26 and 24. Loading and the first call, which compiles the code, are not counted.}
\label{tab:engine}
\small
\begin{tabular}{lrrrrrr}
\toprule
& \multicolumn{3}{c}{1 member, 60 steps of 12\,h} & \multicolumn{3}{c}{50 members, 14 days}\\
\cmidrule(lr){2-4}\cmidrule(lr){5-7}
GPU & PyTorch & Engine & Speed-up & PyTorch & Engine & Speed-up\\
\midrule
H100 (80\,GB) & 2.47 & 0.68 & 3.6$\times$ & 28.7 & 8.8 & 3.3$\times$\\
A100 (40\,GB) & 4.06 & 1.28 & 3.2$\times$ & 50.8 & 16.1 & 3.2$\times$\\
L40 (48\,GB) & 3.43 & 1.51 & 2.3$\times$ & 75.6 & 25.7 & 2.9$\times$\\
V100 (32\,GB) & 43.5$^\dagger$ & 4.6 & 9.5$\times$ & out of memory & 62.9 & --\\
\bottomrule
\end{tabular}

\vspace{3pt}
\parbox{0.86\linewidth}{\footnotesize $^\dagger$ The V100 has no hardware for the 16-bit format of the released model (bfloat16), and PyTorch emulates it, so this time is not a fair baseline.}
\end{table}

\Cref{tab:engine} compares the engine with the plain model. On current data-center GPUs, a 50-member ensemble for 14 days takes 8.8\,s on an H100 and 16.1\,s on an A100, a little more than three times faster than plain PyTorch. The engine matters most on old hardware, where it makes the ensemble possible in the first place. On the V100, which was released in 2017, the plain model lacks hardware support for its 16-bit format and runs out of memory when it computes the ensemble. The engine uses an attention kernel written for this GPU and less than 11\,GB of memory, so the full ensemble finishes in 63\,s, or 1.3\,s per member. A skillful 50-member forecast is therefore possible on hardware that many research groups already own.

The engine does not change the forecast beyond rounding. After four days, its difference from a 32-bit calculation is smaller than that of the plain 16-bit model on all four GPUs (\cref{tab:accuracy}), and over 183 starts of 2020 the CRPS and RMSE of the 50-member ensemble, averaged over 19 variables, differ by at most 0.2\% between the two on every day. The scores in this paper come from the plain model.

\section{Results}
\label{sec:results}

We follow the protocol of WeatherBench~2. Forecasts start at 00 and 12\,UTC on every day of 2020 (732 starts), are interpolated to the 1.5$^\circ$ grid with cubic splines and are compared with ERA5. The ensemble has 50 members, and no calibration is applied. The day on which the step changes from 12 to 24 hours was chosen on 2019. In training and in the loop and noise studies the change came at day~3, and our first test on 2020 used day~3 as well. We then compared changes between day~0 and day~10 on 2019 and repeated the test with day~4, which lowers the RMSE by 0.3\% and the CRPS by 0.1\% on average in 2019. We score 19 variables: 2\,m temperature, 10\,m wind components, sea-level pressure, and geopotential, temperature, humidity and both wind components at 500, 700 and 850\,hPa. These are all variables of Loocas for which WeatherBench~2 provides official IFS scores; the remaining 50 are the same five quantities at the other ten pressure levels. \Cref{tab:all} lists our own scores for all 69. The reference scores of IFS and most other models are the official files. For Sonny, Stormer and U-Cast we ran the released weights ourselves, so that skill and time belong to the same version, and scored them in the same way as Loocas. Our scores for Stormer agree with the official ones for a similar version within 0.2 percentage points of mean skill, and the CRPS of U-Cast that we compared with its paper agrees within about 1\%. \Cref{app:results} contains the raw scores of all models and results that do not fit here.

\subsection{Skill, size and speed}

\Cref{fig:frontier} compares the size, speed and skill of the models. Loocas is the smallest model shown and computes fifty ten-day forecasts in 23.3\,s as an ensemble and in 22.5\,s as deterministic forecasts, less than any other model in the comparison. Our own inference engine (\cref{sec:engine}) reduces this to 12.1 and 11.9\,s.

The deterministic forecast is 13.0\% better than IFS-HRES on average over days 1 to 10. This is more than Pangu-Weather (7.4\%) and Sonny (5.4\%) achieve, but less than ArchesWeather-Mx4 (13.6\%), Stormer (14.9\%), GraphCast (15.2\%) and FuXi (18.6\%). The margin of Loocas is similar on all days, between 12 and 15\%, whereas those of the other models change with lead time. Pangu-Weather, for example, is slightly ahead at day~1 (15.3\% against 14.7\%) and far behind at day~10 (3.1\% against 12.7\%), and GraphCast is ahead up to day~6. Part of the advantage at long lead times may come from smoother fields, which RMSE rewards. In \cref{fig:spectra}, the deterministic forecast of Loocas loses fine-scale power with lead time, as do those of FuXi, GraphCast and Stormer, while Pangu-Weather stays sharper. The CRPS of the ensemble is 6.5\% better than that of IFS-ENS for the eight variables of \cref{fig:frontier}. ArchesWeatherGen (8.7\%) and GenCast (10.7\%) are better still, with 39 and 6 times as many parameters. Because they sample each step with many network calls, and GenCast also works on a much finer grid, they need 6 minutes and almost 27 hours for the same fifty forecasts. U-Cast, which like Loocas needs only one network call per step, is 10.1\% better than IFS-ENS and takes 36\,s, but its four networks hold 3.6 billion parameters, 360 times as many as Loocas. Its lead over Loocas shrinks from 10 percentage points at day~1 to 1 at day~10.

\begin{figure}[t]
\centering
\includegraphics[width=\linewidth]{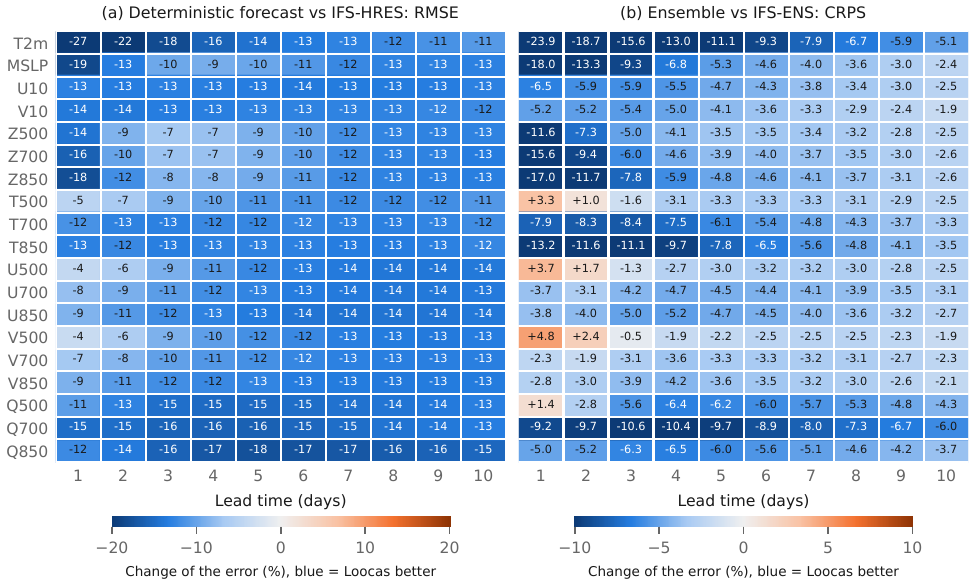}
\caption{Change of the error against the operational forecasts in 2020, for 19 variables. \textbf{(a)}~RMSE of the deterministic forecast against IFS-HRES. \textbf{(b)}~CRPS of the ensemble against IFS-ENS. Blue means that Loocas is better. The numbers after the names are pressure levels in hPa. Note the different color scales.}
\label{fig:scorecard}
\end{figure}

\Cref{fig:scorecard} shows all 19 variables. The deterministic forecast beats IFS-HRES for all of them on every day from 1 to 10. The smallest margin is 3.7\%, for the meridional wind at 500\,hPa on day~1. The ensemble beats IFS-ENS for 15 of them at day~1, for 16 at day~2 and for all from day~3, which amounts to 96\% of the 190 combinations of variable and day. Its mean margin over all 19 variables is 5.0\% and falls from 7.0\% at day~1 to 3.0\% at day~10. The margin of 6.5\% in \cref{fig:frontier} is larger because the eight variables used there include those where Loocas is strongest, such as 2\,m temperature, but only one at 500\,hPa, the level where it is weakest. The only cases in which IFS-ENS is better are wind, temperature and humidity at 500\,hPa during the first two days, by up to 4.8\%. \Cref{fig:skilldet,fig:skillens} show the same comparison by variable and pressure level for all models, and \cref{tab:rmse,tab:crps} list the raw errors.

The global mean hides regional differences (\cref{fig:regions}). The ensemble gains most in the tropics, where its CRPS is 8 to 14\% lower than that of IFS-ENS. In the extratropics of both hemispheres the margin is smaller, between 1 and 4\%, but it is positive on all ten days. IFS-ENS is better over Europe and in the Arctic during the first four days, by up to 4\%. The deterministic forecast is better than IFS-HRES in both hemispheres and in the tropics on all ten days.

\subsection{Ensemble spread}

\begin{figure}[t]
\centering
\includegraphics[width=\linewidth]{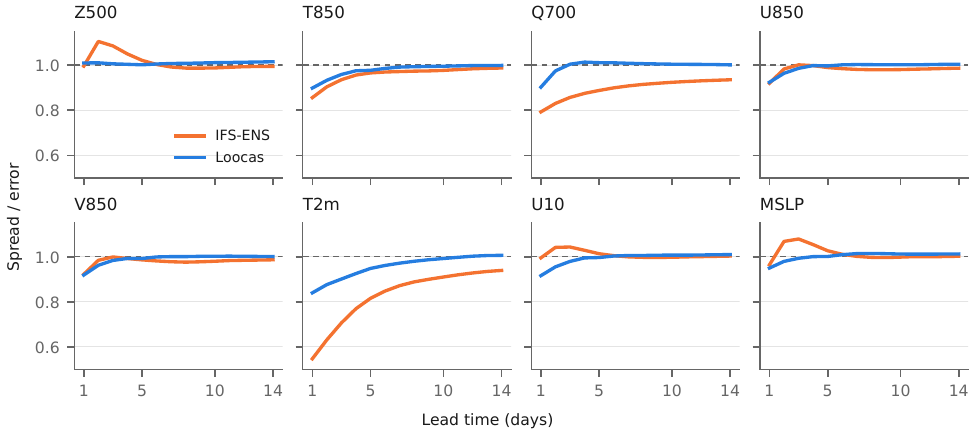}
\caption{Ensemble spread divided by the error of the ensemble mean in 2020, with a correction for the finite number of members. The ideal value is 1. Below 1, the ensemble is too confident.}
\label{fig:ssr}
\end{figure}

An ensemble is useful only if its spread matches its error. \Cref{fig:ssr} therefore shows the unbiased spread--skill ratio of WeatherBench,
\begin{equation}
\text{SSR} = \sqrt{\frac{s^2}{e^2 - s^2/N}} ,
\end{equation}
where $s^2$ is the variance between the members, $e^2$ is the squared error of the ensemble mean, and $N=50$ is now the number of members in the test. Both $s^2$ and $e^2$ are averaged over the globe and all starts before the ratio is taken. The term $s^2/N$ removes the part of the error that comes from the finite size of the ensemble. For IFS-ENS we use the official scores, which store the inverse of this ratio, and invert them. From day~3, the ratio lies between 0.90 and 1.02 for Loocas for all eight variables. On day~1 the ensemble is too confident for most of them, with a minimum of 0.84 for 2\,m temperature. IFS-ENS is further from the ideal value of 1 for 2\,m temperature and humidity. Its value for 2\,m temperature should be read with care, because its members and ERA5 differ systematically near the surface and this difference counts as error. \Cref{fig:ssrall} extends the comparison to all 19 variables and to other learned ensembles, and the rank histograms in \cref{fig:ranks} are nearly flat after the first days, apart from a slight slope for Z500.

Good spread could also be reached with noisy or blurred members. \Cref{fig:spectraens} shows that this is not the case at scales of several hundred kilometers. For five variables at days 1, 5 and 10, the members keep between 89 and 98\% of the power of ERA5 at zonal wavenumbers 31 to 60. \Cref{fig:mapssingle,fig:mapserror,fig:mapsens} show global maps of one forecast and its errors.

\subsection{Heatwaves of 2020 to 2022}
\label{sec:heatwaves}

\begin{figure}[t]
\centering
\includegraphics[width=\linewidth]{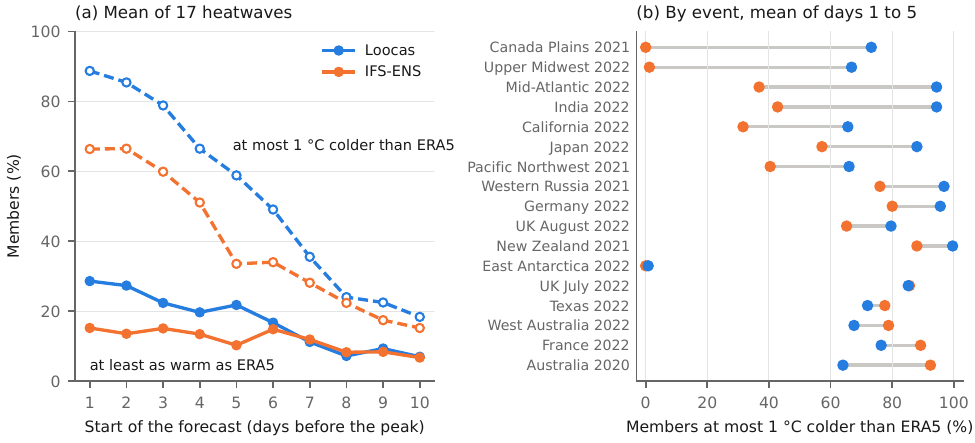}
\caption{Forecasts of 17 heatwaves, for the mean 2\,m temperature over land in the affected region. \textbf{(a)}~Share of the 50 members that are at least as warm as ERA5 at the peak (solid lines), or at most 1\,$^\circ$C colder (dashed lines), by start of the forecast. \textbf{(b)}~The second share for every event, averaged over the starts one to five days before the peak.}
\label{fig:heatwave}
\end{figure}

Average scores say little about extremes. We therefore test both ensembles on heatwaves and use all 17 events that ExtremeWeatherBench \citep{ewb} lists for 2020 to 2022, the years after our training and validation data for which the members of IFS-ENS are public. The regions and dates are those of the benchmark. The peak is the time, at 00 or 12\,UTC, at which the mean 2\,m temperature over land in the region is highest in ERA5, and the forecasts start one to ten days before it. We then count the members that reach this temperature. In an ensemble centered on the truth, about half of them would.

Loocas reaches the peak more often than IFS-ENS (\cref{fig:heatwave}a). One to five days ahead, 20 to 29\% of its members are at least as warm as ERA5, against 10 to 15\% for IFS-ENS. This gap varies strongly between events, and when we resample them, its 90\% range excludes zero only at day~5. The picture is clearer with a tolerance of 1\,$^\circ$C. Then 59 to 89\% of the Loocas members count, against 34 to 67\%, and the range excludes zero up to day~6. The lead does not come from an ensemble that is too warm or too wide. On average over the events, the mean of Loocas is 0.3 to 1.0\,$^\circ$C too cold during the first five days and that of IFS-ENS 0.8 to 1.5\,$^\circ$C, while their spread is nearly the same. The CRPS of the regional temperature, which also penalizes members that are too warm, is 32 to 56\% lower for Loocas on these days.

Over the same five days, Loocas is ahead for 11 of the 17 events (\cref{fig:heatwave}b), most clearly in the Canadian Plains and the Upper Midwest, where almost no member of IFS-ENS comes within 1\,$^\circ$C of the peak. IFS-ENS is ahead for the two events in Australia and for those in France and Texas. The two are level for the British heatwave of July 2022 and for the extraordinary warmth over East Antarctica in March 2022, which both underestimate by 2\,$^\circ$C even one day ahead. More than a week ahead, neither ensemble has a lead, and both means are at least 3\,$^\circ$C too cold. The comparison favors Loocas to some degree, because ERA5 is both the truth and its starting state, whereas IFS-ENS starts from its own analysis and is 0.8\,$^\circ$C too cold on average even one day ahead.

\subsection{Tracks of Atlantic hurricanes in 2020}
\label{sec:cyclones}

\begin{table}[t]
\centering
\caption{Track errors (km) for the Atlantic hurricanes of 2020: mean over members, then over starts, then over storms, $\pm$ the standard deviation between storms. Bold marks the smaller mean. Only times at which the observed wind is at least 34\,kt and both models have at least 20 members with a track are counted, so the number of cases falls with lead time. The rows ``Storms (starts)'' give the number of storms and, in parentheses, the number of forecasts of these storms, each from a different start time.}
\label{tab:cyclones}
\small
\begin{tabular}{lccccc}
\toprule
Lead time (h) & 24 & 48 & 72 & 96 & 120\\
\midrule
\multicolumn{6}{l}{\emph{One start per storm, about 48\,h before peak wind}}\\
Loocas & $\mathbf{63 \pm 18}$ & $\mathbf{124 \pm 53}$ & $\mathbf{226 \pm 150}$ & $\mathbf{245 \pm 105}$ & $\mathbf{359 \pm 129}$\\
IFS-ENS & $75 \pm 16$ & $156 \pm 68$ & $330 \pm 258$ & $348 \pm 200$ & $430 \pm 158$\\
Storms (starts) & 12 (12) & 12 (12) & 10 (10) & 4 (4) & 4 (4)\\
\midrule
\multicolumn{6}{l}{\emph{All 00\,UTC starts}}\\
Loocas & $\mathbf{75 \pm 19}$ & $\mathbf{123 \pm 37}$ & $\mathbf{216 \pm 93}$ & $\mathbf{392 \pm 251}$ & $\mathbf{716 \pm 360}$\\
IFS-ENS & $90 \pm 26$ & $179 \pm 68$ & $280 \pm 120$ & $458 \pm 219$ & $783 \pm 310$\\
Storms (starts) & 13 (75) & 13 (62) & 10 (47) & 10 (35) & 7 (23)\\
\bottomrule
\end{tabular}
\end{table}

\begin{figure}[t]
\centering
\includegraphics[width=\linewidth]{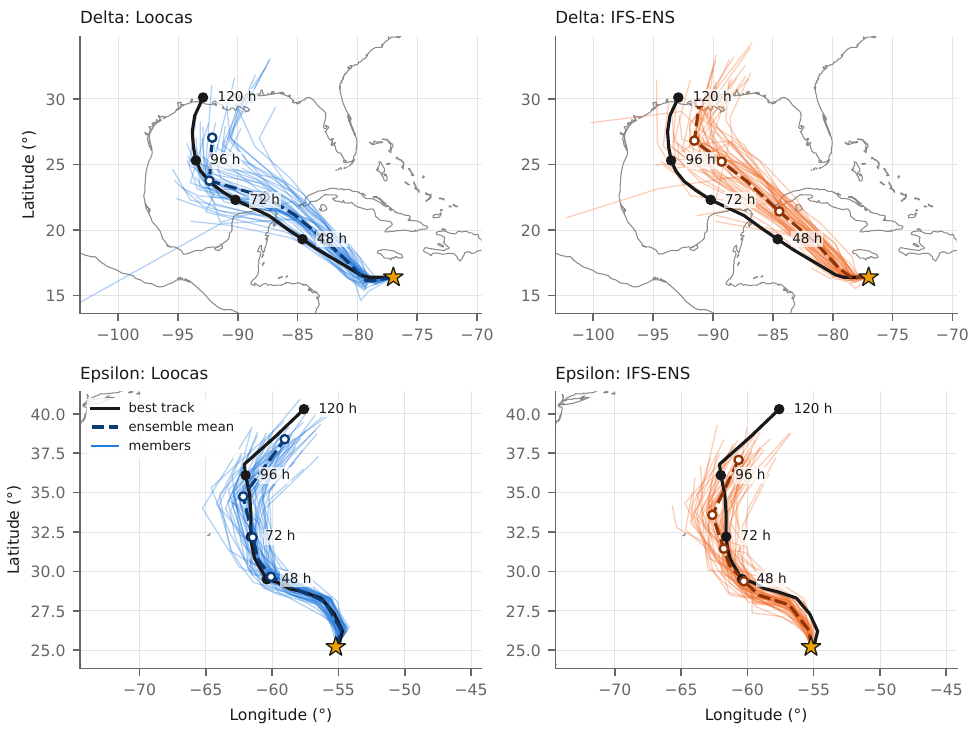}
\caption{Forecast tracks of Delta (from 5~October 2020, 00\,UTC) and Epsilon (from 20~October 2020, 00\,UTC), two of the four hurricanes that kept winds of at least 34\,kt for 120 hours after their start in the main test. Epsilon is the storm with the largest difference between the models after 120 hours; \cref{tab:cyclones} gives the average over all storms. Stars mark the observed position at the start, filled dots the best track and open dots the ensemble mean at 48, 72, 96 and 120 hours. The mean is drawn while at least 20 of the 50 members have a track.}
\label{fig:cyclones}
\end{figure}

We also test whether Loocas can predict where a hurricane goes, with a protocol close to that of Hyan \citep{liu2026hyan}. We use all 14 Atlantic storms of 2020 that reached hurricane strength and compare the 50 members of both ensembles with the best tracks of IBTrACS \citep{knapp2010ibtracs}. The main test has one start per storm, at the first 00 or 12\,UTC time within the 48 hours before peak wind. Because this gives few cases, a second test uses every 00\,UTC time at which the storm had winds of at least 34\,kt. Both models are evaluated on the 1.5$^\circ$ grid with the same tracker, which follows each member separately from the observed center. It adapts the pressure criteria of ExtremeWeatherBench \citep{ewb} and TempestExtremes \citep{ullrich2021tempest} and accepts a minimum of sea-level pressure inside a closed contour. We set its limits on ERA5 for the storms of 2019 and fixed all rules before scoring any forecast.

In the main test, the track errors of Loocas are 17 to 32\% smaller than those of IFS-ENS at lead times of one to five days (\cref{tab:cyclones,fig:cyclones}), although only four storms remain after day~3. For Epsilon, the members of Loocas are on average 281\,km from the observed position after 120 hours and those of IFS-ENS 461\,km. For Delta, Loocas is closer at days 1 to 3 but farther away at days 4 and 5 (478 against 417\,km after 120 hours). The second test confirms the advantage for the first three days, with errors that are 16 to 32\% smaller, and when the storms are resampled, the 90\% range of this difference excludes zero. At day~4 the error is 14\% smaller and the range only just excludes zero, and at day~5 the difference of 8\% is within the range of chance. Stricter limits of the tracker lead to the same picture.

This comparison is subject to several caveats. First, two weak storms, Marco and Nana, are missing from the main test because almost no Loocas member had a closed low for them, while some IFS members did. Second, Loocas starts from ERA5, whose analysis at 00\,UTC uses observations up to 09\,UTC that were not available to the operational forecast. Finally, only the position is scored, since the 1.5$^\circ$ grid is far too coarse for the intensity of a hurricane.

\section{Discussion}

The results show that a model with few parameters can be more accurate than the operational ensemble when it uses them several times. Reuse does not make a forecast step cheaper than in an ordinary network of the same depth and width, and the speed of Loocas also comes from its coarse grid and narrow blocks. At 1.4$^\circ$, a grid cell is about 150\,km wide, so the model can predict where a hurricane goes but not how strong it becomes, and the local peak of a heatwave is averaged over the whole cell. Several models in \cref{fig:frontier} run on a grid that is more than five times finer, which explains part of their size and running time.

Some of the comparisons should be read with care. Loocas is trained on ERA5 and scored against it, as are the other learned models, which gives all of them an advantage over IFS that is largest during the first days. This may also contribute to the lead over IFS-ENS in the tropics. Running times depend on software and numerical precision as well as on the model, even though we timed all models on the same type of GPU and with the precision of their released code. Our ablations are mostly single training runs, so differences of a few tenths of a percent may be chance. The controlled loop runs are also short, at about 2\% of the updates of the base stage. Although larger models score better in them at every size we tried (\cref{fig:loop}b), they usually also need more updates to reach their full accuracy.

\section{Conclusion}
Numerical models repeat one set of equations, and our results show that a learned model can profit from repetition as well. Loocas repeats two Transformer blocks and two convolutional blocks in each of four passes per forecast step and stores only 9.9 million parameters. One small noise layer inside the loop turns it into an ensemble whose CRPS is on average 5\% lower than that of IFS-ENS and that computes fifty ten-day forecasts in 23 seconds on one GPU, or in 12 with our engine. Most larger learned models are still more accurate, above all in the first days, but they need between 4 and 360 times as many parameters, and a model this small is easy to share, run and study. In our loop study, training with a fixed number of passes was 3 to 5\% better than training with a random one, more than four passes brought little, and at equal size the looped model was about 2\% better than a network without shared weights. Adding a state at full resolution to the loop brought about 6\% more at the same size, so where a loop works matters more than how often it runs.

\section*{Code and data}
Code, weights and scores are available at \url{https://github.com/ZhanxiangHua/loocas}, together with runnable scripts for the loop study, the noise ablation, the heatwaves, the hurricane tracks, the speed and skill of other models, and all figures. The noise ablation was run with an earlier version of the code and then ported to the released one. ERA5, IFS forecasts and the official scores come from WeatherBench~2, and the best tracks from IBTrACS.

\section*{Acknowledgments}
We would like to acknowledge high-performance computing support from the Derecho system (\href{https://doi.org/10.5065/qx9a-pg09}{doi:10.5065/qx9a-pg09}) and the Casper system provided by the NSF National Center for Atmospheric Research (NCAR), sponsored by the National Science Foundation. We also acknowledge the use of AI tools, mainly Gemini (Google) along with Claude (Anthropic), for coding and writing assistance. We thank Google for providing free access to Google Antigravity and its Gemini models through its program to accelerate scientific workflows.

\bibliographystyle{unsrtnat}
\bibliography{loocas}

\clearpage
\appendix
\setcounter{topnumber}{4}\setcounter{bottomnumber}{3}\setcounter{totalnumber}{6}
\renewcommand{\topfraction}{0.97}\renewcommand{\bottomfraction}{0.95}\renewcommand{\textfraction}{0.02}\renewcommand{\floatpagefraction}{0.75}
\section{Network architecture}
\label{app:network}

This section completes the description in \cref{sec:model}. \Cref{tab:config} lists the sizes and \cref{tab:params} shows where the parameters are.

\paragraph{Inputs.} The network receives 147 channels: the normalized state and its last change (69 variables each, listed in \cref{tab:all}), four constant fields (surface geopotential, land--sea mask, standard deviation and slope of the orography) and five channels of sunlight. The sunlight channels are computed from the date alone and hold the cosine of the solar zenith angle at the end of the step, its mean over the step, its change over the step, and the sine and cosine of the time of year. The channels are sorted into two groups. The first contains wind, geopotential, pressure and orography, and the second contains temperature, humidity, the land--sea mask and sunlight.

\paragraph{From grid to tokens.} A full-resolution path applies a $3\times3$ convolution to 64 channels and a residual block with two more convolutions. A linear layer and a normalization turn these 64 channels into the 192 channels of the state $u_0$. In parallel, each of the 147 channels is embedded separately in patches of $2\times2$ cells with six features per patch, and each group is then mixed into the $d=448$ channels of a token. The two groups and the patches of the full-resolution path are added and normalized. Finally, a fixed sine--cosine position code and a learned vector of 16 numbers per location are added. All convolutions continue across the poles and the date line: a row beyond the pole is the nearest row shifted by half a circle, with the sign of the wind reversed.

\paragraph{Transformer block.} Let $x$ be the tokens that enter a block and $c$ the conditioning vector, which is a sum of learned embeddings of the step length and the depth $\tau_r$. The block computes
\begin{align}
x' &= x + \gamma_1(x,c)\; a_1(c) \odot \operatorname{norm}\Big(\operatorname{Attention}\big(\operatorname{LN}(x)\odot(1+s_1(c)) + b_1(c)\big)\Big),\\
x'' &= x' + \gamma_2(x,c)\; a_2(c) \odot \operatorname{norm}\Big(\operatorname{FFN}\big(\operatorname{LN}(x')\odot(1+s_2(c)) + b_2(c)\big)\Big),
\end{align}
where $\operatorname{LN}$ is layer normalization and $\operatorname{norm}$ is the root-mean-square normalization of \cref{eq:loop}. The vectors $s_i$, $b_i$ and $a_i$ (scale, shift and output gate) are predicted from $c$ through a bottleneck of 32 numbers and start at zero, so that an untrained block changes nothing. The scalar $\gamma_i(x,c)=2\operatorname{sigmoid}(\cdot)$ is computed for each token, so that the block can act more strongly at some places than at others. In a forecast step that we examined, this gate varies between 0.7 and 2 for the attention but stays at its maximum of 2 for the feed-forward layer. The entry and exit blocks use $\gamma_i=1$.

Attention is global over all 8,192 tokens with 14 heads of 32 channels. Queries and keys are normalized, and their positions enter through a rotary embedding made for the sphere: half of the channel pairs rotate with longitude at the whole wavenumbers 1, 2, 3, 4, 6, 8, 12 and 16, so that $0^\circ$ and $360^\circ$ coincide, and the other half rotate with latitude. The feed-forward layer is
\begin{equation}
\operatorname{FFN}(u) = W_3\Big[\big(\operatorname{SiLU}(W_1u)\odot W_2u\big)\odot(1+p_\phi) + q_\phi\Big],
\end{equation}
where $W_1$, $W_2$ and $W_3$ are weight matrices and the learned vectors $p_\phi$ and $q_\phi$ depend on the latitude row $\phi$ of the token.

\paragraph{ConvNeXt block.} Let $u$ be the state at full resolution and $c'$ the embedding of the step length. A block computes
\begin{equation}
u' = u + \big(\gamma + a(c')\big)\odot V_2\,\operatorname{GELU}\Big(V_1\big(\operatorname{LN}(D_r * u)\odot(1+s(c')) + b(c')\big)\Big) ,
\end{equation}
where $D_r$ holds one $7\times7$ filter for each of the 192 channels in pass $r$ and $*$ is the convolution on the sphere. The matrices $V_1$ and $V_2$ widen the features to 768 channels and return them to 192. The learned vector $\gamma$ starts at 0.1, and $s$, $b$ and $a$ are predicted through a bottleneck of 16 numbers. The maps into the tokens and into the decoder start at zero, so that at first the second state has no influence on the forecast. In the trained model, the filters of passes 2 to 4 resemble each other, with a mean cosine similarity of 0.94 to 0.96, whereas those of the first pass differ more (0.79 to 0.84).

\paragraph{After the loop.} The exit block sees the last state together with a weighted mean of what each pass has changed:
\begin{equation}
h = z_K + \tanh(\kappa)\odot\sum_{r=1}^{K} \omega_r\,(z_r - z_0), \qquad
\omega_r = \operatorname{softmax}_r\!\left(\frac{(A z_K)\cdot\big(B(z_r-z_0)+k(\tau_{r-1})\big)}{\sqrt{32}}\right) .
\end{equation}
Here $z_r$ is the state after $r$ passes, $A$ and $B$ are learned matrices that map a token to 32 numbers, $k(\tau)$ is a learned key interpolated as in \cref{eq:depth}, and $\kappa$ is a learned gate per channel. The weights $\omega_r$ are computed for each token. The temperature and humidity group of the input is added once more before the exit block.

\paragraph{Decoder.} The forecast is the sum of two paths. A linear layer maps each token directly to the 69 variables in its $2\times2$ cells. A second path maps the tokens to 96 channels, interpolates them to the full grid, joins them with the 64 channels of the input path and the sunlight, and applies a convolution, a residual block and a last convolution that starts at zero. The noise layer of the decoder disturbs the 64 channels of the input path, to which a linear map of the final state $u_K$ is then added.

\begin{table}[ht]
\centering
\begin{minipage}[t]{0.47\linewidth}
\centering
\caption{Sizes of the network.}
\label{tab:config}
\footnotesize\setlength{\tabcolsep}{4pt}
\begin{tabular}[t]{lr}
\toprule
Grid & $128\times256$ (1.4$^\circ$)\\
Tokens & $64\times128=8{,}192$\\
Channels $d$ per token & 448\\
Attention heads & 14 of 32 channels\\
Hidden channels of the FFN & 1,088\\
Passes $K$ & 4\\
Transformer block calls per step & 10\\
Depth centers & 4\\
Rank of the correction per pass & 8\\
Rank for entry and exit blocks & 40\\
Rank of the conditioning & 32\\
Channels of input and output path & 64 and 96\\
\midrule
Channels at full resolution & 192\\
ConvNeXt blocks & 2, run 3 times per pass\\
Their hidden channels & 768\\
Filters, own set per pass & $7\times7$\\
\midrule
Random fields in the loop & $3\times32$\\
Random fields in the decoder & 16\\
Style vector, loop and decoder & 64 and 32\\
Hidden units of the gate & 16\\
Overall factor $\alpha$ & 0.235\\
\bottomrule
\end{tabular}
\end{minipage}\hfill
\begin{minipage}[t]{0.50\linewidth}
\centering
\caption{Parameters by component.}
\label{tab:params}
\footnotesize\setlength{\tabcolsep}{4pt}
\begin{tabular}[t]{lrr}
\toprule
Component & Parameters & Share\\
\midrule
Blocks A and B, shared weights & 4,817,680 & 48.6\%\\
Input layers and embeddings & 879,802 & 8.9\%\\
Corrections of entry and exit blocks & 753,920 & 7.6\%\\
Exchange between the two states & 714,176 & 7.2\%\\
ConvNeXt blocks & 701,312 & 7.1\%\\
Decoder & 623,833 & 6.3\%\\
Input added at every pass & 609,728 & 6.1\%\\
Corrections per pass (\cref{eq:lora}) & 438,272 & 4.4\%\\
Conditioning of the blocks & 209,668 & 2.1\%\\
Embedding of the depth & 67,904 & 0.7\%\\
Noise layers & 66,796 & 0.7\%\\
Weighted mean of the passes & 29,248 & 0.3\%\\
$3\times3$ convolution in the loop & 7,168 & 0.1\%\\
\midrule
Total & 9,919,507 & 100\%\\
\bottomrule
\end{tabular}
\end{minipage}
\end{table}

\FloatBarrier
\section{Training details}
\label{app:training}

\Cref{tab:settings} lists the settings of every stage. Each update averages the gradient over four GPUs, and in stages 1, 2, 4 and 5 a batch contains either 12-hour or 24-hour steps. The weights that are validated and released are running averages of the trained ones, except in stage 4. Checkpoints were chosen on 2019 only. Muon uses momentum 0.95 and weight decay 0.05, and AdamW uses $\beta=(0.9,0.95)$ and weight decay 0.01. The gradients are computed in 32~bit except inside the attention and the ConvNeXt blocks, because with 16~bit everywhere, the gradient of a trained model had an error that did not average out over many batches. The first part of stage 1 still ran in 16~bit. Forecasts use 16~bit, which changes their RMSE by less than 0.15\% on average. We measured about 170 GPU-hours on A100s for the ensemble model with all its stages, and about 105 for the deterministic forecast.

\begin{table}[ht]
\centering
\caption{Settings of the training stages of \cref{tab:stages}. ``Batch'' is the number of start times over all four GPUs; the ensemble stages compute four members for each. ``Decay'' is the share of the stage during which the learning rate falls to its final value. Stage 3 was planned for 18,240 updates and ended early, before its learning rate had started to fall. Its GPU-hours include the updates after the chosen point.}
\label{tab:settings}
\small
\begin{tabular}{llrrrrrr}
\toprule
& Stage & Updates & Batch & Learning rate & Final rate & Decay & GPU-hours\\
\midrule
1 & Base & 80,000 & 16 & $5.0\cdot10^{-4}$ & $1.0\cdot10^{-5}$ & 35\% & 49\\
2 & Fine-tuning & 54,750 & 16 & $1.5\cdot10^{-4}$ & $3.0\cdot10^{-6}$ & 40\% & 32\\
3 & Rollout & 4,104 & 16 & $4.0\cdot10^{-5}$ & -- & -- & 23\\
4 & Noise layers & 1,000 & 8 & $1.0\cdot10^{-3}$ & $2.0\cdot10^{-4}$ & 100\% & \multirow{3}{*}{65}\\
5 & Ensemble & 15,000 & 8 & $1.2\cdot10^{-4}$ & $6.0\cdot10^{-6}$ & 47\% & \\
6 & Ensemble rollout & 8,000 & 4 & $6.0\cdot10^{-5}$ & $3.0\cdot10^{-5}$ & 100\% & \\
\bottomrule
\end{tabular}
\end{table}

\paragraph{Losses of the deterministic forecast.} Stage 1 minimizes the area-weighted RMSE of the normalized change, averaged over variables with the weights of Stormer \citep{nguyen2023stormer}, which grow with pressure, plus a small term that compares zonal power spectra and a small loss on a forecast made from the middle of the loop. In stages 2 and 3, the loss is a weighted mean of ratios over the 69 variables and the wind speed at 10\,m and three pressure levels,
\begin{equation}
\mathcal{L}_\text{RMSE} = \frac{\sum_v w_v\,\text{RMSE}_v/\text{RMSE}^{\text{start}}_v}{\sum_v w_v} ,
\end{equation}
where $\text{RMSE}^{\text{start}}_v$ is the error of variable $v$ at the same lead time at the start of the stage and $w_v$ is a fixed weight that grows with pressure and is larger for geopotential, sea-level pressure and wind. The weights of temperature and wind at 500\,hPa are doubled, at the expense of the two lowest pressure levels. In stage 3, the loss is averaged over lead times with weights of 1.5, 3 and 1.5 at 12, 24 and 48 hours, 0.75 and 0.5 at 36 and 60 hours, 1 at day~3 and 0.75 after that. The sharpness penalty of stage 3 is the mean of $\log^2(P^\text{forecast}_{v,b}/P^\text{ERA5}_{v,b})$ over variables and four bands $b$ of wavelengths between 400 and 4,000\,km, where $P$ is the power in the band. Its weight is 0.3.

\paragraph{Losses of the ensemble.} The full loss of stages 4 to 6 is
\begin{equation}
\mathcal{L} = \mathcal{L}_\text{CRPS} + 0.25\,\mathcal{L}_\text{patch} + 0.5\,\mathcal{L}_\text{wave} .
\end{equation}
The patch term has the same form as $\mathcal{L}_\text{CRPS}$, but replaces the absolute difference in one cell by the root mean square difference over the surrounding $3\times3$ cells. The wave term is $\mathcal{L}_\text{CRPS}$ applied to the amplitudes of the zonal waves with wavenumbers up to 100, each divided by its usual amplitude in ERA5, because short waves would otherwise be too weak to count. All terms leave out differences within a pair of members.

\FloatBarrier
\section{Inference engine}
\label{app:engine}

The engine of \cref{sec:engine} contains the following optimizations.

\paragraph{Work done once.} For each step length and pass, the engine merges the low-rank corrections of \cref{eq:lora} and the conditioning into the weight matrices. The scale and shift $u\odot(1+s)+b$ in front of a linear layer $Wu+w$ become a new matrix $W\operatorname{diag}(1+s)$ and a new offset $w+Wb$, so they cost nothing during the forecast. The contributions of constant inputs, such as orography and location, are stored as fixed offsets. Sunlight is the same for all members and is computed once for all steps.

\paragraph{Convolutions at full resolution.} The ConvNeXt blocks are called 24 times per step, on 32,768 points with 192 channels, and take a little less than half of the time. One kernel computes the $7\times7$ filters and the layer normalization together. It works on patches of $4\times16$ points, because neighboring points share most of their inputs, and it handles the poles and the date line by index arithmetic instead of padding. A second kernel computes both linear layers of the channel mixing, so that the 768 channels between them never leave the registers. On an A100, the two kernels take 0.12 and 0.16\,ms per call and member. PyTorch needs 0.54\,ms for the first operation, and 0.24\,ms for the second in compiled form.

\paragraph{Joined kernels.} The plain model runs many small GPU operations one after the other. The engine joins them in kernels written in Triton. One kernel, for example, adds the input to the state, normalizes the result and computes the token gate while reading the state only once. Another adds the noise, evaluates the state gate and rescales the state. Images keep their channels last throughout, which removes all transpositions around the convolutions.

\paragraph{Attention.} Global attention over 8,192 tokens is the other large part of the running time. Since queries and keys are normalized, their products are bounded, and the engine checks this bound for the given weights when it starts. The exponential in the softmax then cannot overflow, and the kernel can skip the search for the maximum that general kernels need. The scaling factor of the softmax is folded into the tables of the rotary embedding. Attention is computed in tiles that fit into fast memory, an idea of FlashAttention \citep{dao2022flash}, with a different tile layout for each GPU generation. The V100 has matrix units that Triton cannot address, so its kernel is written in CUDA C++, and the channel mixing of the ConvNeXt blocks uses PyTorch on this GPU. \Cref{tab:attention} compares the kernels with the fastest attention in PyTorch.

\paragraph{Replay.} The first call compiles a step and records it as a CUDA graph. Later calls replay the graph without returning to Python between operations.

\begin{table}[ht]
\centering
\begin{minipage}[t]{0.44\linewidth}
\centering
\caption{Time of one attention call per member (ms), in batches of 25 members (V100: 17). Measured with the development version of the engine.}
\label{tab:attention}
\small
\begin{tabular}[t]{lrrr}
\toprule
GPU & PyTorch & Ours & Speed-up\\
\midrule
H100 & 0.42 & 0.30 & 1.4$\times$\\
A100 & 0.95 & 0.56 & 1.7$\times$\\
L40 & 0.98 & 0.78 & 1.3$\times$\\
V100 & 6.01 & 3.33 & 1.8$\times$\\
\bottomrule
\end{tabular}
\end{minipage}\hfill
\begin{minipage}[t]{0.52\linewidth}
\centering
\caption{Effect of rounding: root mean square difference of Z500 (m$^2$/s$^2$) between a 16-bit and a 32-bit calculation of the same forecast after four days, for two members started on 5~March 2019. This is not the forecast error, which is much larger: the RMSE of the deterministic forecast is 128 at day~3 and 279 at day~5. A difference of 10\,m$^2$/s$^2$ is about 1\,m in height.}
\label{tab:accuracy}
\small
\begin{tabular}[t]{lrr}
\toprule
GPU & PyTorch, 16 bit & Our engine, 16 bit\\
\midrule
H100 & 24.5 & 15.8\\
A100 & 28.3 & 16.8\\
L40 & 24.9 & 16.6\\
V100 & 23.3 & 1.9\\
\bottomrule
\end{tabular}
\end{minipage}
\end{table}

The engine is more precise than the plain 16-bit model because it keeps the state in 32 bit and uses 16 bit only inside matrix products and convolutions. On the V100 it uses float16, which has three more bits of precision than bfloat16.

\FloatBarrier
\section{Additional results}
\label{app:results}

\subsection{Metrics}
For one variable and lead time, let $f_i$ be the forecast of member $i$ of $N$, $\bar f$ the ensemble mean and $y$ the value in ERA5. With $\langle\cdot\rangle$ for the area-weighted mean over the globe and all starts,
\begin{equation}
\text{RMSE} = \sqrt{\langle(\bar f-y)^2\rangle}, \qquad
\text{CRPS} = \Big\langle \frac{1}{N}\sum_{i}|f_i-y| - \frac{1}{2N(N-1)}\sum_{i,j}|f_i-f_j| \Big\rangle ,
\end{equation}
where a deterministic forecast has $N=1$ and only an RMSE. The skill against a reference is $1-\text{RMSE}/\text{RMSE}_\text{ref}$, and in the same way for the CRPS. The power spectra are squared amplitudes of the Fourier transform along each latitude circle, averaged over latitudes from 30 to 60$^\circ$ in both hemispheres, members and starts.

\subsection{Size, speed and skill of all models}
\begin{table}[ht]
\centering
\caption{The numbers behind \cref{fig:frontier}. Time is for 50 ten-day forecasts on one A100 (80\,GB) at the fastest batch size, for the released code and for a compiled version (PyTorch models only; Pangu-Weather and FuXi use ONNX Runtime with a fixed batch size of one). ``Per step'' is the compiled time for one member and one step of the model's own length. Sonny and Stormer needed a small code change to compile. Parameters count all networks that take part in a ten-day forecast. Pangu-Weather is its 24-hour network. U-Cast has four networks, but each member uses only one. GenCast is timed with the attention code that its authors provide for GPUs; they report that it runs about three times faster on their TPUs.}
\label{tab:speed}
\small
\begin{tabular}{lrrrrr}
\toprule
Model & Parameters (M) & Released (s) & Compiled (s) & Per step (ms) & Skill (\%)\\
\midrule
\multicolumn{6}{l}{\emph{Deterministic forecasts, RMSE against IFS-HRES}}\\
Loocas (ours) & 9.9 & 37.3 & 22.5 & 32.1 & +13.0\\
Sonny & 23.6 & 49.5 & 30.0 & 8.6 & +5.4\\
GraphCast & 36.7 & 813.3 & 813.3 & 406.6 & +15.2\\
Pangu-Weather & 64.0 & 381.6 & 381.6 & 763.3 & +7.4\\
ArchesWeather-Mx4 & 338.6 & 176.6 & 83.6 & 167.3 & +13.6\\
Stormer & 468.8 & 2,570.4 & 2,446.9 & 699.1 & +14.9\\
FuXi & 3,130.0 & 1,393.9 & 1,393.9 & 696.9 & +18.6\\
Loocas, our engine & 9.9 & -- & 11.9 & 17.0 & +13.0\\
\midrule
\multicolumn{6}{l}{\emph{Ensembles, CRPS against IFS-ENS}}\\
Loocas (ours) & 9.9 & 38.1 & 23.3 & 33.3 & +6.5\\
GenCast & 57.0 & 96,343.3 & 96,343.3 & 96,343.3 & +10.7\\
ArchesWeatherGen & 383.8 & 744.8 & 357.7 & 715.5 & +8.7\\
U-Cast & 3,580.0 & 50.1 & 36.4 & 36.4 & +10.1\\
Loocas, our engine & 9.9 & -- & 12.1 & 17.3 & +6.5\\
\bottomrule
\end{tabular}
\end{table}

Precision follows each released inference code: 16~bit for Loocas, Sonny, U-Cast, ArchesWeather, ArchesWeatherGen, GraphCast and FuXi, and 32~bit for Stormer, Pangu-Weather and GenCast. Sonny and Stormer average three forecasts with different step lengths, and the time includes all three.

\subsection{Raw scores}
\Cref{tab:rmse,tab:crps} contain the errors behind \cref{fig:frontier}, and \cref{tab:all} those of Loocas for all 69 variables. The ensemble is well calibrated in the troposphere but not at 50\,hPa, where the spread is up to 19\% too small for geopotential and 29\% for temperature, and 84 to 87\% too small for humidity, which hardly varies there. We gave the stratosphere little weight in training.

\begin{table}[ht]
\centering
\caption{RMSE of deterministic forecasts in 2020 at lead times of 1, 3, 5, 7 and 10 days. Bold marks the smallest value. FuXi does not provide humidity.}
\label{tab:rmse}
\scriptsize
\setlength{\tabcolsep}{3.4pt}
\begin{tabular}{l*{10}{r}}
\toprule
& 1 & 3 & 5 & 7 & 10 & 1 & 3 & 5 & 7 & 10\\
\midrule
 & \multicolumn{5}{c}{Z500 (m$^2$/s$^2$)} & \multicolumn{5}{c}{T850 (K)}\\
\cmidrule(lr){2-6}\cmidrule(lr){7-11}
IFS-HRES & 47.2 & 137.2 & 305.5 & 522.3 & 802.7 & 0.73 & 1.18 & 1.84 & 2.65 & 3.65\\
Loocas & 40.5 & 127.9 & 278.6 & 460.6 & 700.5 & 0.64 & 1.02 & 1.60 & 2.30 & 3.20\\
Sonny & 50.1 & 152.8 & 321.1 & 514.5 & 729.7 & 0.68 & 1.15 & 1.81 & 2.52 & 3.29\\
GraphCast & \textbf{39.8} & \textbf{124.2} & \textbf{274.3} & 467.9 & 731.9 & \textbf{0.52} & \textbf{0.95} & \textbf{1.56} & 2.34 & 3.36\\
Pangu-Weather & 44.3 & 133.8 & 294.3 & 501.1 & 778.2 & 0.62 & 1.06 & 1.71 & 2.52 & 3.55\\
ArchesWeather-Mx4 & 41.9 & 132.2 & 288.7 & 473.8 & 693.6 & 0.59 & 1.01 & 1.63 & 2.33 & 3.12\\
Stormer & 45.7 & 135.4 & 284.7 & 459.7 & 669.6 & 0.60 & 1.02 & 1.60 & 2.26 & 3.04\\
FuXi & 40.1 & 125.4 & 277.1 & \textbf{433.5} & \textbf{631.7} & 0.55 & 0.98 & 1.60 & \textbf{2.15} & \textbf{2.92}\\
\midrule
 & \multicolumn{5}{c}{Q700 (g/kg)} & \multicolumn{5}{c}{U850 (m/s)}\\
\cmidrule(lr){2-6}\cmidrule(lr){7-11}
IFS-HRES & 0.654 & 1.015 & 1.316 & 1.572 & 1.848 & 1.30 & 2.34 & 3.68 & 5.02 & 6.46\\
Loocas & 0.557 & 0.855 & 1.105 & 1.340 & 1.604 & 1.19 & 2.06 & 3.19 & 4.32 & 5.57\\
Sonny & 0.570 & 0.913 & 1.198 & 1.420 & 1.629 & 1.28 & 2.28 & 3.50 & 4.62 & 5.65\\
GraphCast & \textbf{0.474} & \textbf{0.798} & 1.061 & 1.307 & 1.592 & \textbf{1.00} & \textbf{1.94} & \textbf{3.13} & 4.37 & 5.78\\
Pangu-Weather & 0.538 & 0.882 & 1.191 & 1.475 & 1.794 & 1.17 & 2.11 & 3.39 & 4.72 & 6.21\\
ArchesWeather-Mx4 & 0.513 & 0.828 & 1.098 & 1.324 & 1.541 & 1.17 & 2.07 & 3.24 & 4.35 & 5.41\\
Stormer & 0.520 & 0.818 & \textbf{1.053} & \textbf{1.248} & \textbf{1.450} & 1.14 & 2.05 & 3.16 & 4.20 & 5.26\\
FuXi & -- & -- & -- & -- & -- & 1.03 & 1.97 & 3.16 & \textbf{3.97} & \textbf{4.97}\\
\midrule
 & \multicolumn{5}{c}{V850 (m/s)} & \multicolumn{5}{c}{T2m (K)}\\
\cmidrule(lr){2-6}\cmidrule(lr){7-11}
IFS-HRES & 1.32 & 2.36 & 3.72 & 5.10 & 6.53 & 0.89 & 1.13 & 1.52 & 2.04 & 2.69\\
Loocas & 1.20 & 2.09 & 3.25 & 4.42 & 5.66 & 0.65 & 0.92 & 1.30 & 1.78 & 2.40\\
Sonny & 1.32 & 2.31 & 3.56 & 4.70 & 5.66 & 0.62 & 0.98 & 1.45 & 1.95 & 2.48\\
GraphCast & \textbf{1.02} & \textbf{1.97} & \textbf{3.17} & 4.45 & 5.82 & \textbf{0.51} & \textbf{0.82} & \textbf{1.25} & 1.81 & 2.56\\
Pangu-Weather & 1.19 & 2.15 & 3.45 & 4.81 & 6.25 & 0.57 & 0.92 & 1.39 & 1.97 & 2.68\\
ArchesWeather-Mx4 & 1.20 & 2.10 & 3.30 & 4.43 & 5.43 & 0.52 & 0.83 & 1.28 & 1.78 & 2.32\\
Stormer & 1.16 & 2.07 & 3.19 & 4.24 & 5.19 & 0.61 & 0.90 & 1.29 & 1.73 & 2.25\\
FuXi & 1.05 & 2.00 & 3.22 & \textbf{4.04} & \textbf{4.99} & 0.53 & 0.85 & 1.27 & \textbf{1.65} & \textbf{2.17}\\
\midrule
 & \multicolumn{5}{c}{U10 (m/s)} & \multicolumn{5}{c}{MSLP (hPa)}\\
\cmidrule(lr){2-6}\cmidrule(lr){7-11}
IFS-HRES & 0.86 & 1.61 & 2.57 & 3.51 & 4.48 & 0.63 & 1.50 & 3.09 & 5.07 & 7.49\\
Loocas & 0.75 & 1.40 & 2.23 & 3.04 & 3.91 & 0.51 & 1.35 & 2.79 & 4.45 & 6.53\\
Sonny & 0.83 & 1.56 & 2.45 & 3.22 & 3.91 & 0.60 & 1.61 & 3.23 & 4.97 & 6.78\\
GraphCast & \textbf{0.66} & \textbf{1.32} & \textbf{2.18} & 3.06 & 4.01 & \textbf{0.49} & \textbf{1.32} & \textbf{2.76} & 4.54 & 6.82\\
Pangu-Weather & 0.73 & 1.44 & 2.36 & 3.29 & 4.29 & 0.55 & 1.44 & 2.97 & 4.87 & 7.25\\
ArchesWeather-Mx4 & 0.75 & 1.41 & 2.25 & 3.02 & 3.72 & 0.52 & 1.40 & 2.89 & 4.58 & 6.41\\
Stormer & 0.74 & 1.39 & \textbf{2.18} & 2.90 & 3.58 & 0.55 & 1.43 & 2.85 & 4.44 & 6.25\\
FuXi & \textbf{0.66} & 1.33 & 2.20 & \textbf{2.74} & \textbf{3.41} & \textbf{0.49} & \textbf{1.32} & 2.77 & \textbf{4.17} & \textbf{5.84}\\
\bottomrule
\end{tabular}
\end{table}

\begin{table}[ht]
\centering
\caption{CRPS of ensembles in 2020 at lead times of 1, 3, 5, 7 and 10 days. Bold marks the smallest value. NeuralGCM-ENS does not provide surface variables.}
\label{tab:crps}
\scriptsize
\setlength{\tabcolsep}{3.4pt}
\begin{tabular}{l*{10}{r}}
\toprule
& 1 & 3 & 5 & 7 & 10 & 1 & 3 & 5 & 7 & 10\\
\midrule
 & \multicolumn{5}{c}{Z500 (m$^2$/s$^2$)} & \multicolumn{5}{c}{T850 (K)}\\
\cmidrule(lr){2-6}\cmidrule(lr){7-11}
IFS-ENS & 24.1 & 59.3 & 116.3 & 183.4 & 263.8 & 0.37 & 0.55 & 0.78 & 1.03 & 1.34\\
Loocas & 21.3 & 56.3 & 112.2 & 177.1 & 257.3 & 0.32 & 0.49 & 0.72 & 0.97 & 1.30\\
GenCast & 20.2 & 54.3 & 108.3 & 172.7 & 253.6 & \textbf{0.27} & \textbf{0.46} & \textbf{0.69} & \textbf{0.95} & \textbf{1.28}\\
ArchesWeatherGen & 21.2 & 55.8 & 110.8 & 174.8 & 254.1 & 0.30 & 0.47 & 0.70 & 0.96 & 1.29\\
U-Cast & \textbf{19.7} & \textbf{53.9} & \textbf{108.0} & \textbf{171.7} & \textbf{253.2} & 0.28 & \textbf{0.46} & \textbf{0.69} & \textbf{0.95} & 1.29\\
NeuralGCM-ENS & 22.9 & 54.9 & 108.4 & 172.8 & 253.5 & 0.33 & 0.50 & 0.71 & 0.97 & 1.29\\
\midrule
 & \multicolumn{5}{c}{Q700 (g/kg)} & \multicolumn{5}{c}{U850 (m/s)}\\
\cmidrule(lr){2-6}\cmidrule(lr){7-11}
IFS-ENS & 0.283 & 0.427 & 0.542 & 0.634 & 0.725 & 0.65 & 1.06 & 1.54 & 1.99 & 2.46\\
Loocas & 0.257 & 0.382 & 0.490 & 0.583 & 0.682 & 0.62 & 1.01 & 1.47 & 1.91 & 2.39\\
GenCast & \textbf{0.222} & 0.367 & 0.480 & 0.576 & 0.676 & \textbf{0.54} & \textbf{0.96} & 1.43 & 1.89 & 2.38\\
ArchesWeatherGen & 0.236 & 0.366 & 0.476 & 0.572 & \textbf{0.674} & 0.60 & 0.99 & 1.44 & 1.89 & \textbf{2.37}\\
U-Cast & 0.228 & \textbf{0.365} & \textbf{0.475} & \textbf{0.571} & 0.675 & 0.55 & \textbf{0.96} & \textbf{1.42} & \textbf{1.87} & \textbf{2.37}\\
NeuralGCM-ENS & 0.263 & 0.380 & 0.485 & 0.578 & 0.678 & 0.66 & 1.01 & 1.46 & 1.90 & 2.38\\
\midrule
 & \multicolumn{5}{c}{V850 (m/s)} & \multicolumn{5}{c}{T2m (K)}\\
\cmidrule(lr){2-6}\cmidrule(lr){7-11}
IFS-ENS & 0.65 & 1.05 & 1.52 & 1.96 & 2.38 & 0.40 & 0.49 & 0.61 & 0.75 & 0.91\\
Loocas & 0.63 & 1.00 & 1.46 & 1.90 & 2.33 & 0.30 & 0.42 & 0.54 & 0.69 & 0.86\\
GenCast & \textbf{0.55} & 0.97 & 1.43 & 1.87 & 2.32 & \textbf{0.21} & \textbf{0.34} & \textbf{0.48} & \textbf{0.64} & \textbf{0.83}\\
ArchesWeatherGen & 0.61 & 0.99 & 1.44 & 1.87 & \textbf{2.31} & 0.24 & 0.37 & 0.51 & 0.66 & 0.85\\
U-Cast & 0.56 & \textbf{0.96} & \textbf{1.41} & \textbf{1.85} & \textbf{2.31} & 0.24 & 0.37 & 0.51 & 0.67 & 0.87\\
NeuralGCM-ENS & 0.66 & 1.01 & 1.45 & 1.88 & 2.32 & -- & -- & -- & -- & --\\
\midrule
 & \multicolumn{5}{c}{U10 (m/s)} & \multicolumn{5}{c}{MSLP (hPa)}\\
\cmidrule(lr){2-6}\cmidrule(lr){7-11}
IFS-ENS & 0.41 & 0.68 & 1.00 & 1.30 & 1.60 & 0.32 & 0.66 & 1.19 & 1.79 & 2.47\\
Loocas & 0.39 & 0.64 & 0.95 & 1.25 & 1.56 & 0.26 & 0.59 & 1.12 & 1.72 & 2.41\\
GenCast & \textbf{0.33} & \textbf{0.60} & \textbf{0.92} & 1.23 & 1.55 & \textbf{0.25} & \textbf{0.58} & \textbf{1.10} & \textbf{1.69} & \textbf{2.39}\\
ArchesWeatherGen & 0.37 & 0.62 & 0.93 & 1.24 & 1.55 & 0.26 & 0.59 & 1.12 & 1.71 & 2.40\\
U-Cast & 0.35 & 0.61 & \textbf{0.92} & \textbf{1.22} & \textbf{1.54} & \textbf{0.25} & \textbf{0.58} & \textbf{1.10} & \textbf{1.69} & 2.40\\
NeuralGCM-ENS & -- & -- & -- & -- & -- & -- & -- & -- & -- & --\\
\bottomrule
\end{tabular}
\end{table}

\FloatBarrier
\begin{center}
\scriptsize\renewcommand{\arraystretch}{0.9}
\setlength{\tabcolsep}{4pt}
\begin{longtable}{l*{12}{r}}
\caption{Loocas in 2020 for all 69 variables on its own $1.4^\circ$ grid, at lead times of 1, 3, 5 and 10 days. Units: Z in m$^2$/s$^2$, U and V in m/s, T in K, Q in g/kg, MSLP in hPa. The numbers after the names are pressure levels in hPa. Spread / error is the ratio defined in \cref{sec:results}.}\label{tab:all}\\
\toprule
& \multicolumn{4}{c}{RMSE, deterministic forecast} & \multicolumn{4}{c}{CRPS, ensemble} & \multicolumn{4}{c}{Spread / error}\\
\cmidrule(lr){2-5}\cmidrule(lr){6-9}\cmidrule(lr){10-13}
& 1 & 3 & 5 & 10 & 1 & 3 & 5 & 10 & 1 & 3 & 5 & 10\\
\midrule
\endfirsthead
\toprule
& \multicolumn{4}{c}{RMSE, deterministic forecast} & \multicolumn{4}{c}{CRPS, ensemble} & \multicolumn{4}{c}{Spread / error}\\
\cmidrule(lr){2-5}\cmidrule(lr){6-9}\cmidrule(lr){10-13}
& 1 & 3 & 5 & 10 & 1 & 3 & 5 & 10 & 1 & 3 & 5 & 10\\
\midrule
\endhead
\bottomrule
\endfoot
T2m & 0.60 & 0.90 & 1.28 & 2.39 & 0.28 & 0.40 & 0.53 & 0.85 & 0.93 & 0.94 & 0.97 & 1.00\\
U10 & 0.74 & 1.40 & 2.23 & 3.91 & 0.38 & 0.63 & 0.95 & 1.56 & 0.96 & 0.99 & 1.00 & 1.01\\
V10 & 0.76 & 1.44 & 2.32 & 4.15 & 0.39 & 0.66 & 0.99 & 1.64 & 0.96 & 1.00 & 1.00 & 1.01\\
MSLP & 0.50 & 1.35 & 2.79 & 6.53 & 0.26 & 0.59 & 1.12 & 2.41 & 0.98 & 1.00 & 1.00 & 1.01\\
\midrule
Z50 & 109.5 & 258.6 & 398.3 & 846.1 & 58.1 & 114.4 & 158.4 & 281.9 & 0.95 & 0.87 & 0.84 & 0.81\\
Z100 & 67.4 & 150.6 & 269.7 & 713.6 & 38.2 & 74.4 & 120.3 & 268.3 & 0.93 & 0.93 & 0.92 & 0.94\\
Z150 & 59.2 & 137.3 & 274.3 & 773.4 & 34.1 & 70.5 & 126.3 & 303.2 & 0.96 & 0.98 & 1.00 & 1.01\\
Z200 & 56.1 & 150.0 & 321.6 & 890.7 & 31.3 & 73.2 & 140.5 & 337.8 & 1.01 & 1.02 & 1.02 & 1.02\\
Z250 & 55.1 & 167.3 & 367.1 & 974.6 & 29.5 & 76.9 & 152.4 & 358.8 & 1.04 & 1.03 & 1.02 & 1.03\\
Z300 & 53.9 & 172.4 & 376.6 & 966.8 & 28.3 & 76.8 & 152.6 & 352.1 & 1.05 & 1.02 & 1.01 & 1.02\\
Z400 & 46.7 & 152.3 & 331.7 & 835.3 & 24.2 & 65.8 & 131.7 & 302.6 & 1.04 & 1.01 & 1.01 & 1.02\\
Z500 & 40.6 & 127.9 & 278.6 & 700.5 & 21.3 & 56.3 & 112.2 & 257.2 & 1.01 & 1.01 & 1.00 & 1.01\\
Z600 & 36.9 & 110.9 & 240.8 & 603.5 & 19.4 & 49.2 & 97.6 & 223.0 & 0.99 & 1.01 & 1.00 & 1.01\\
Z700 & 35.4 & 101.4 & 217.6 & 536.9 & 18.7 & 45.5 & 88.8 & 200.0 & 0.98 & 1.00 & 1.00 & 1.01\\
Z850 & 35.6 & 98.6 & 207.0 & 493.7 & 18.8 & 43.7 & 84.0 & 183.5 & 0.98 & 1.00 & 1.00 & 1.01\\
Z925 & 36.8 & 101.5 & 211.6 & 498.7 & 19.4 & 44.9 & 85.8 & 185.6 & 0.98 & 1.00 & 1.00 & 1.01\\
Z1000 & 39.3 & 106.6 & 220.3 & 514.5 & 20.6 & 47.1 & 89.3 & 191.8 & 0.98 & 1.00 & 1.00 & 1.01\\
\midrule
U50 & 2.54 & 3.78 & 4.74 & 7.06 & 1.29 & 1.73 & 2.01 & 2.73 & 0.94 & 0.87 & 0.85 & 0.80\\
U100 & 2.34 & 3.05 & 3.82 & 6.45 & 1.21 & 1.55 & 1.91 & 3.01 & 0.87 & 0.92 & 0.91 & 0.93\\
U150 & 2.40 & 3.27 & 4.39 & 8.27 & 1.24 & 1.67 & 2.22 & 3.85 & 0.93 & 1.00 & 1.00 & 1.00\\
U200 & 2.32 & 3.57 & 5.30 & 10.39 & 1.21 & 1.82 & 2.61 & 4.65 & 0.97 & 1.03 & 1.02 & 1.01\\
U250 & 2.28 & 3.90 & 6.14 & 11.74 & 1.20 & 1.98 & 2.93 & 5.09 & 0.98 & 1.02 & 1.02 & 1.02\\
U300 & 2.14 & 3.92 & 6.25 & 11.60 & 1.13 & 1.96 & 2.93 & 4.97 & 0.99 & 1.02 & 1.01 & 1.02\\
U400 & 1.80 & 3.38 & 5.32 & 9.64 & 0.97 & 1.67 & 2.49 & 4.19 & 0.96 & 1.01 & 1.00 & 1.01\\
U500 & 1.52 & 2.80 & 4.35 & 7.89 & 0.83 & 1.41 & 2.07 & 3.49 & 0.94 & 1.00 & 1.00 & 1.00\\
U600 & 1.40 & 2.45 & 3.75 & 6.77 & 0.75 & 1.24 & 1.81 & 3.02 & 0.93 & 0.99 & 1.00 & 1.00\\
U700 & 1.33 & 2.24 & 3.40 & 6.07 & 0.70 & 1.13 & 1.64 & 2.71 & 0.93 & 0.99 & 1.00 & 1.00\\
U850 & 1.18 & 2.07 & 3.19 & 5.58 & 0.62 & 1.00 & 1.47 & 2.39 & 0.96 & 1.00 & 1.00 & 1.00\\
U925 & 1.07 & 2.00 & 3.19 & 5.58 & 0.54 & 0.91 & 1.37 & 2.27 & 0.96 & 1.00 & 1.00 & 1.01\\
U1000 & 0.83 & 1.54 & 2.45 & 4.35 & 0.42 & 0.70 & 1.05 & 1.74 & 0.97 & 1.00 & 1.01 & 1.01\\
\midrule
V50 & 2.41 & 3.04 & 3.63 & 5.56 & 1.25 & 1.47 & 1.63 & 2.16 & 0.91 & 0.91 & 0.92 & 0.88\\
V100 & 2.34 & 2.93 & 3.67 & 6.34 & 1.22 & 1.49 & 1.82 & 2.88 & 0.89 & 0.95 & 0.94 & 0.97\\
V150 & 2.39 & 3.27 & 4.48 & 8.58 & 1.24 & 1.66 & 2.24 & 3.89 & 0.94 & 1.00 & 1.00 & 1.01\\
V200 & 2.32 & 3.63 & 5.55 & 11.16 & 1.22 & 1.86 & 2.70 & 4.83 & 0.98 & 1.03 & 1.02 & 1.02\\
V250 & 2.29 & 4.01 & 6.47 & 12.72 & 1.22 & 2.03 & 3.05 & 5.32 & 0.97 & 1.01 & 1.01 & 1.03\\
V300 & 2.19 & 4.05 & 6.61 & 12.56 & 1.16 & 2.00 & 3.03 & 5.16 & 0.97 & 1.01 & 1.01 & 1.02\\
V400 & 1.84 & 3.48 & 5.61 & 10.32 & 0.99 & 1.70 & 2.55 & 4.26 & 0.95 & 1.00 & 1.00 & 1.01\\
V500 & 1.55 & 2.86 & 4.54 & 8.32 & 0.85 & 1.42 & 2.11 & 3.49 & 0.94 & 1.00 & 1.00 & 1.01\\
V600 & 1.41 & 2.48 & 3.87 & 7.03 & 0.76 & 1.24 & 1.82 & 2.98 & 0.92 & 0.99 & 0.99 & 1.01\\
V700 & 1.33 & 2.25 & 3.47 & 6.20 & 0.70 & 1.12 & 1.63 & 2.63 & 0.92 & 0.99 & 0.99 & 1.00\\
V850 & 1.19 & 2.07 & 3.24 & 5.65 & 0.62 & 1.00 & 1.45 & 2.32 & 0.95 & 1.00 & 1.00 & 1.01\\
V925 & 1.09 & 2.05 & 3.30 & 5.83 & 0.55 & 0.93 & 1.40 & 2.31 & 0.95 & 0.99 & 1.00 & 1.01\\
V1000 & 0.85 & 1.59 & 2.56 & 4.66 & 0.44 & 0.72 & 1.09 & 1.83 & 0.96 & 1.00 & 1.01 & 1.01\\
\midrule
T50 & 1.24 & 1.75 & 2.14 & 3.14 & 0.62 & 0.85 & 0.99 & 1.29 & 0.87 & 0.81 & 0.78 & 0.71\\
T100 & 0.94 & 1.28 & 1.63 & 2.77 & 0.48 & 0.65 & 0.81 & 1.25 & 0.88 & 0.89 & 0.88 & 0.87\\
T150 & 0.68 & 1.01 & 1.46 & 2.83 & 0.35 & 0.51 & 0.71 & 1.19 & 0.91 & 0.95 & 0.94 & 0.93\\
T200 & 0.63 & 1.08 & 1.77 & 3.45 & 0.33 & 0.52 & 0.78 & 1.34 & 0.94 & 0.98 & 0.97 & 0.96\\
T250 & 0.57 & 1.02 & 1.62 & 2.83 & 0.30 & 0.49 & 0.70 & 1.13 & 0.94 & 0.98 & 0.98 & 0.98\\
T300 & 0.52 & 0.89 & 1.34 & 2.42 & 0.27 & 0.43 & 0.61 & 1.00 & 0.94 & 0.99 & 0.99 & 1.00\\
T400 & 0.48 & 0.87 & 1.43 & 2.91 & 0.26 & 0.43 & 0.64 & 1.14 & 0.95 & 0.99 & 1.00 & 1.02\\
T500 & 0.45 & 0.87 & 1.46 & 3.00 & 0.25 & 0.43 & 0.65 & 1.17 & 0.94 & 0.99 & 0.99 & 1.01\\
T600 & 0.46 & 0.87 & 1.45 & 2.98 & 0.25 & 0.43 & 0.65 & 1.18 & 0.93 & 0.98 & 0.99 & 1.00\\
T700 & 0.49 & 0.88 & 1.45 & 2.97 & 0.26 & 0.43 & 0.65 & 1.18 & 0.94 & 0.98 & 0.98 & 1.00\\
T850 & 0.63 & 1.02 & 1.60 & 3.20 & 0.32 & 0.49 & 0.71 & 1.30 & 0.92 & 0.97 & 0.98 & 1.00\\
T925 & 0.58 & 0.97 & 1.53 & 3.00 & 0.28 & 0.44 & 0.65 & 1.16 & 0.92 & 0.97 & 0.98 & 1.00\\
T1000 & 0.57 & 0.89 & 1.35 & 2.59 & 0.27 & 0.40 & 0.56 & 0.96 & 0.91 & 0.96 & 0.98 & 1.00\\
\midrule
Q50 & 0.0001 & 0.0001 & 0.0001 & 0.0002 & 0.0000 & 0.0001 & 0.0001 & 0.0001 & 0.16 & 0.14 & 0.13 & 0.13\\
Q100 & 0.0002 & 0.0003 & 0.0003 & 0.0004 & 0.0001 & 0.0001 & 0.0001 & 0.0002 & 0.82 & 0.82 & 0.78 & 0.74\\
Q150 & 0.0015 & 0.0017 & 0.0019 & 0.0024 & 0.0006 & 0.0007 & 0.0008 & 0.0010 & 0.96 & 0.96 & 0.96 & 0.96\\
Q200 & 0.0084 & 0.0105 & 0.0118 & 0.0152 & 0.0034 & 0.0042 & 0.0048 & 0.0061 & 0.97 & 1.00 & 1.00 & 0.99\\
Q250 & 0.0281 & 0.0369 & 0.0426 & 0.0553 & 0.0110 & 0.0145 & 0.0171 & 0.0220 & 0.98 & 1.02 & 1.01 & 1.01\\
Q300 & 0.0613 & 0.0832 & 0.0987 & 0.133 & 0.0242 & 0.0330 & 0.0396 & 0.0521 & 0.94 & 1.01 & 1.00 & 1.00\\
Q400 & 0.171 & 0.242 & 0.299 & 0.415 & 0.0696 & 0.0983 & 0.122 & 0.164 & 0.91 & 1.01 & 1.00 & 0.99\\
Q500 & 0.303 & 0.453 & 0.576 & 0.821 & 0.128 & 0.189 & 0.241 & 0.330 & 0.92 & 1.02 & 1.02 & 1.00\\
Q600 & 0.423 & 0.644 & 0.833 & 1.211 & 0.188 & 0.281 & 0.362 & 0.503 & 0.91 & 1.02 & 1.02 & 1.01\\
Q700 & 0.553 & 0.852 & 1.103 & 1.602 & 0.254 & 0.379 & 0.488 & 0.680 & 0.93 & 1.02 & 1.02 & 1.01\\
Q850 & 0.672 & 0.999 & 1.265 & 1.808 & 0.317 & 0.456 & 0.573 & 0.785 & 0.91 & 0.99 & 1.01 & 1.01\\
Q925 & 0.518 & 0.730 & 0.934 & 1.440 & 0.239 & 0.330 & 0.418 & 0.604 & 0.92 & 0.98 & 0.99 & 0.99\\
Q1000 & 0.378 & 0.566 & 0.780 & 1.399 & 0.183 & 0.268 & 0.358 & 0.578 & 0.90 & 0.96 & 0.99 & 1.00\\

\end{longtable}
\end{center}

\subsection{Skill by variable, pressure level and region}
\begin{figure}[ht]
\centering
\includegraphics[width=0.92\linewidth]{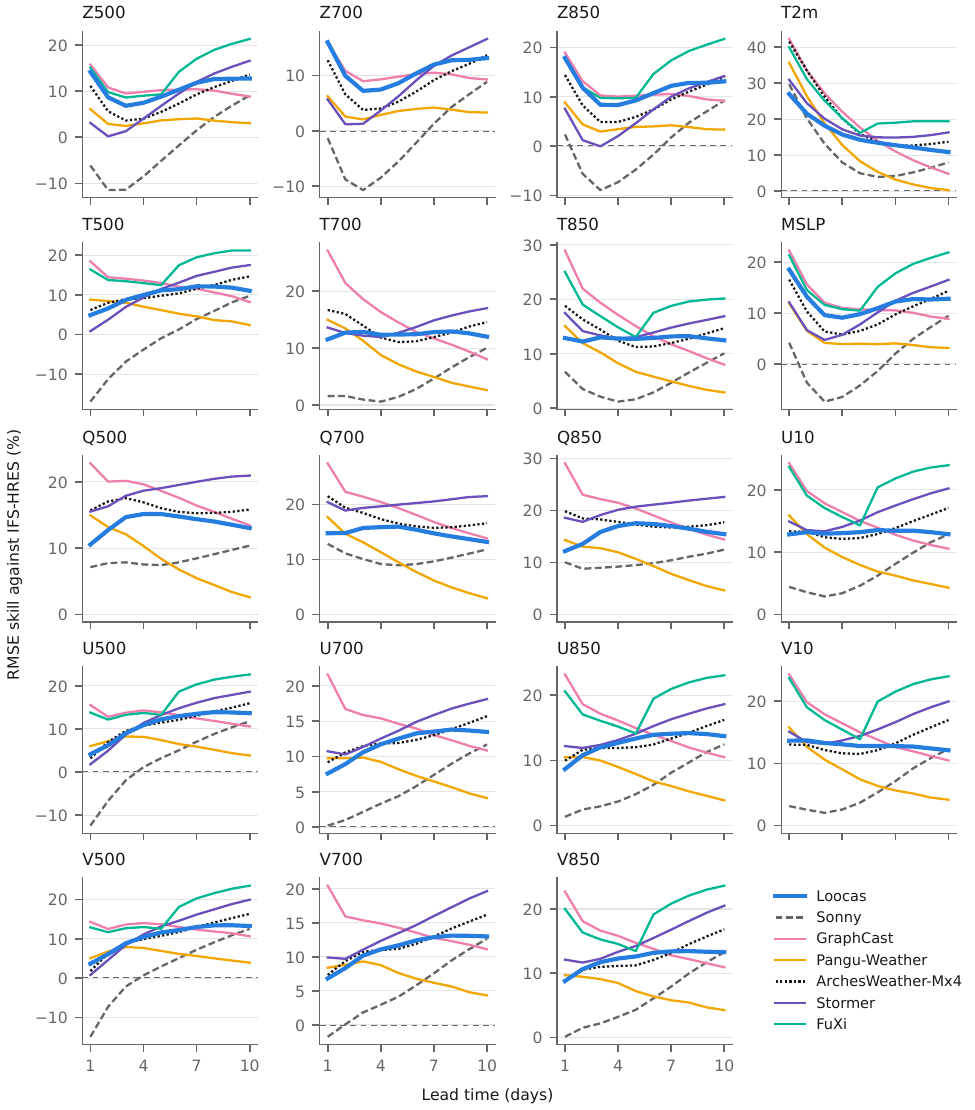}
\caption{RMSE skill of deterministic forecasts against IFS-HRES in 2020 for 19 variables. The numbers after the names are pressure levels in hPa. Values above zero are better than IFS-HRES. The vertical axes differ between panels.}
\label{fig:skilldet}
\end{figure}

\begin{figure}[ht]
\centering
\includegraphics[width=\linewidth]{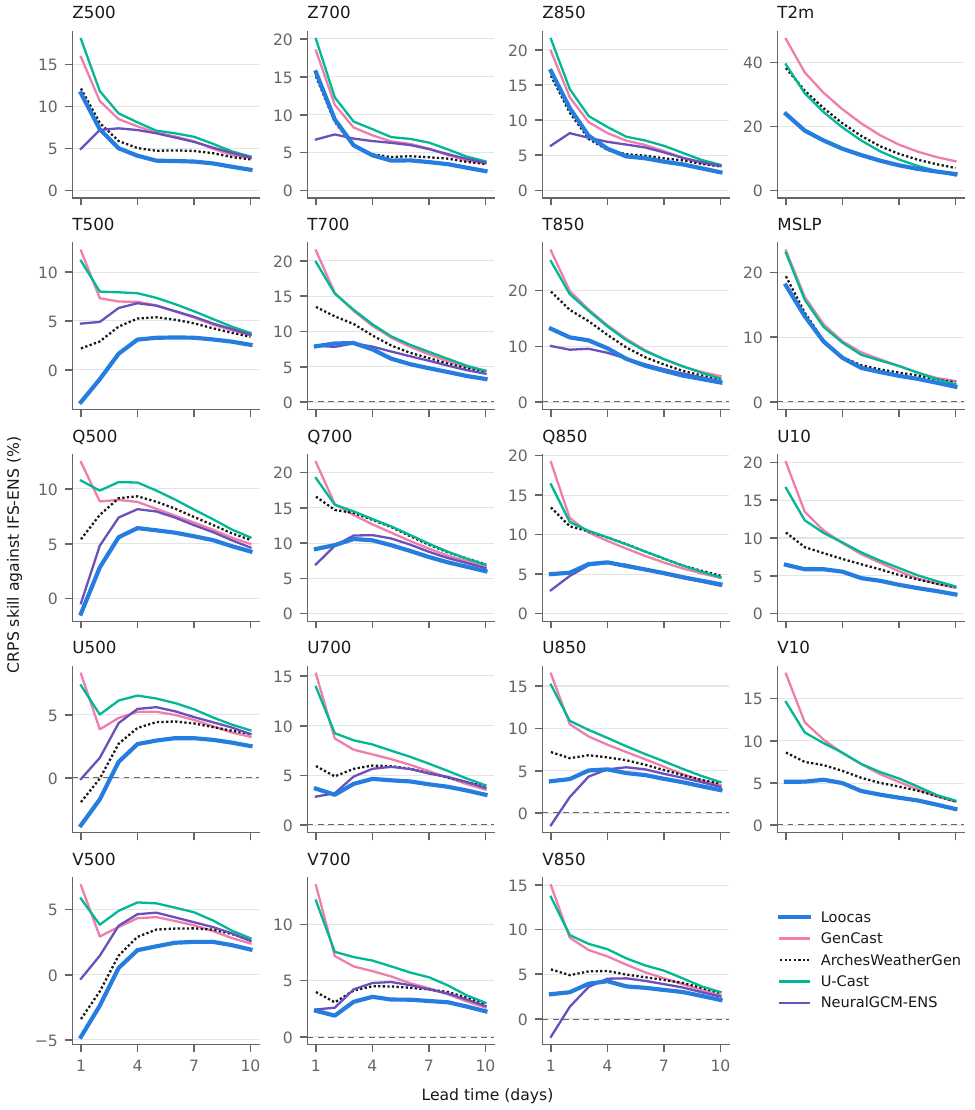}
\caption{CRPS skill of ensembles against IFS-ENS in 2020 for 19 variables. Values above zero are better than IFS-ENS. The vertical axes differ between panels.}
\label{fig:skillens}
\end{figure}

\begin{figure}[ht]
\centering
\includegraphics[width=\linewidth]{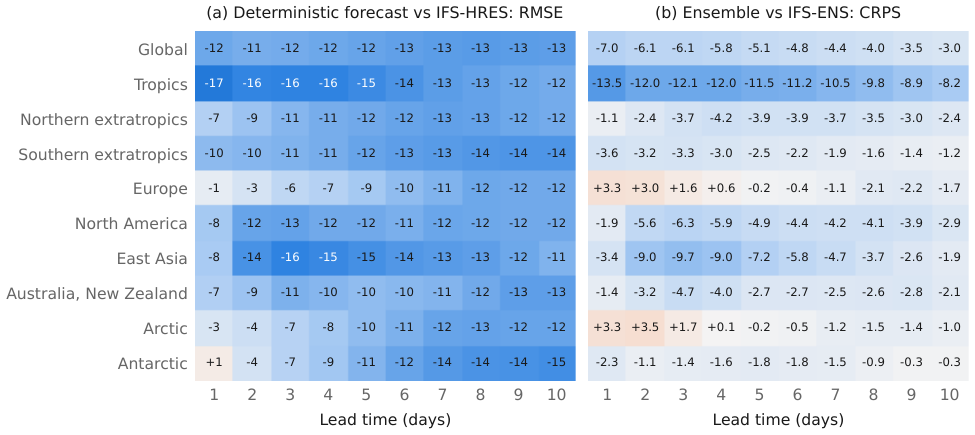}
\caption{Change of the error against the operational forecasts by region, in percent, as a mean over 19 variables. Blue means that Loocas is better. The tropics reach from 20$^\circ$S to 20$^\circ$N. The regions are those of WeatherBench.}
\label{fig:regions}
\end{figure}

\Cref{fig:skilldet,fig:skillens} resolve the skill by variable and lead time, and \cref{fig:regions} by region. FuXi switches from one network to the next at day~5, which causes the jump in its curves.

\subsection{Spread and calibration}
\begin{figure}[ht]
\centering
\includegraphics[width=\linewidth]{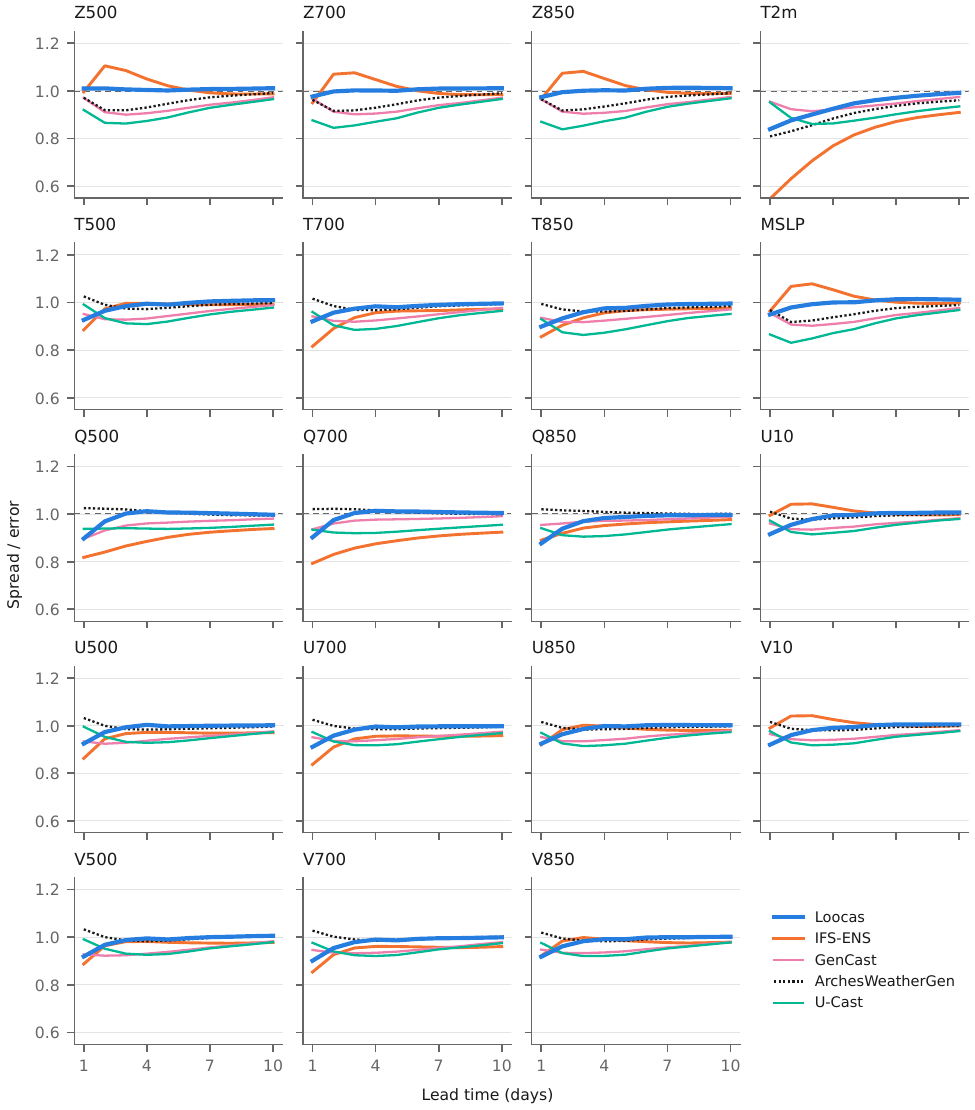}
\caption{Ensemble spread divided by the error of the ensemble mean in 2020 for 19 variables. The ideal value is 1.}
\label{fig:ssrall}
\end{figure}

\begin{figure}[ht]
\centering
\includegraphics[width=\linewidth]{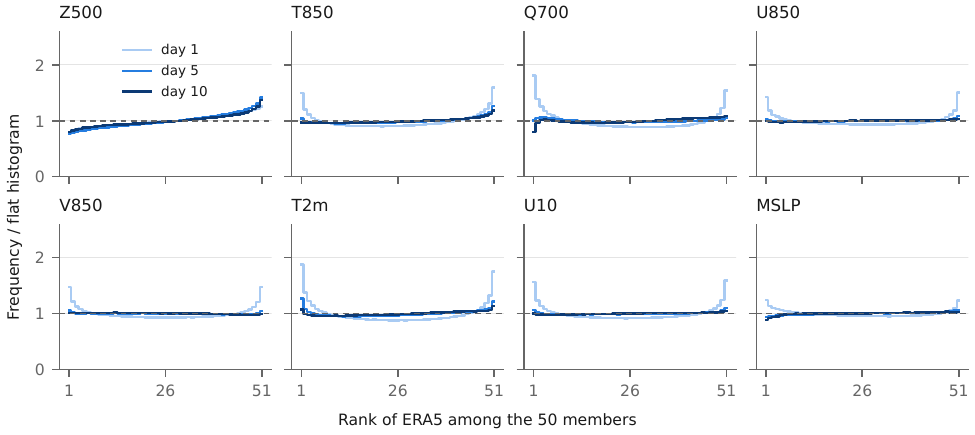}
\caption{Rank of ERA5 among the 50 members of Loocas in 2020. The dashed line marks a perfectly calibrated ensemble.}
\label{fig:ranks}
\end{figure}

\Cref{fig:ssrall} compares the spread of five ensembles. Averaged over the 19 variables, the ratio of Loocas is 0.92 at day~1, 0.99 at day~5 and 1.00 at day~10. In \cref{fig:ranks}, a flat line would mean that ERA5 is equally likely to take any rank among the members. At day~1, ERA5 lies outside the ensemble somewhat too often, most of all for 2\,m temperature (7.1\% of all cases, against 3.9\% for a perfect ensemble) and humidity. By day~5 this excess has mostly gone. A slope for Z500 at all lead times shows that these forecasts are slightly too low on average.

\subsection{Power spectra}
\label{app:spectra}
\begin{figure}[ht]
\centering
\includegraphics[width=\linewidth]{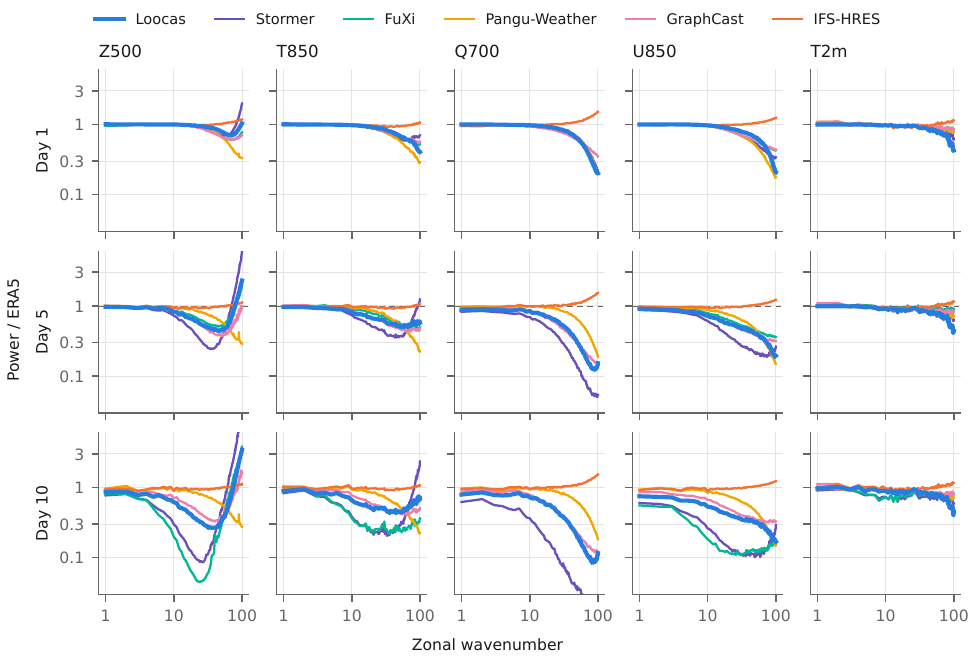}
\caption{Power of deterministic forecasts divided by that of ERA5, by zonal wavenumber, between 30 and 60$^\circ$ latitude in 2020. Values below 1 mean that the forecast is smoother than ERA5. FuXi does not provide humidity.}
\label{fig:spectra}
\end{figure}

\begin{figure}[ht]
\centering
\includegraphics[width=\linewidth]{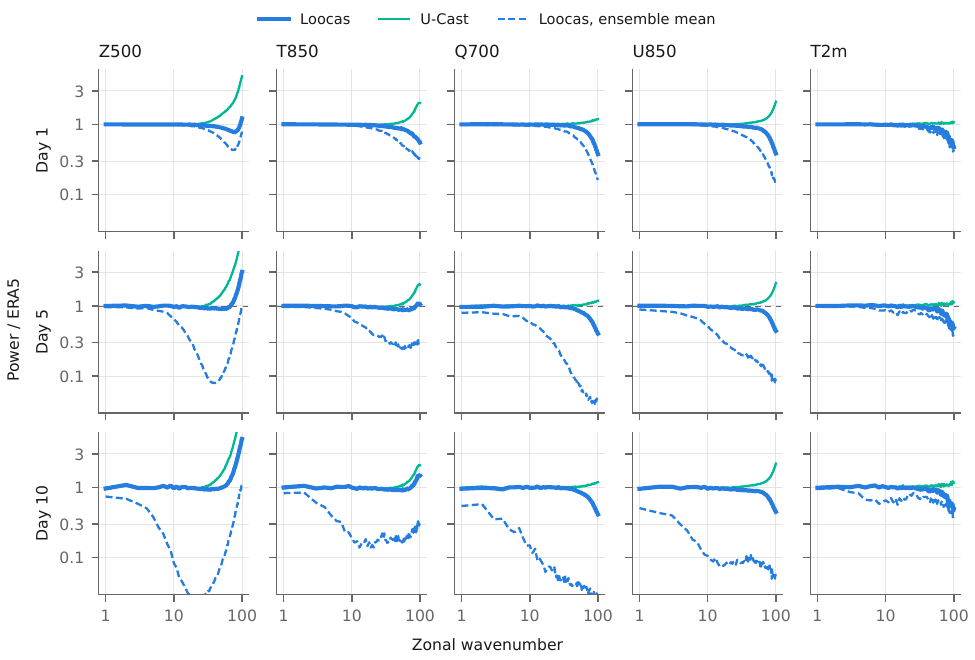}
\caption{As \cref{fig:spectra}, for the individual members of Loocas and U-Cast and for the ensemble mean of Loocas.}
\label{fig:spectraens}
\end{figure}

A forecast that is trained for a low RMSE becomes smoother with lead time, because it avoids details whose position is uncertain. \Cref{fig:spectra} shows this effect as the ratio of the power in the forecast to that in ERA5. At day~10 and wavenumbers 31 to 60, corresponding to wavelengths of roughly 500 to 900\,km at 45$^\circ$ latitude, the deterministic forecast of Loocas keeps 32\% of the power of Z500, compared with 61\% for Pangu-Weather, 40\% for Stormer, 37\% for GraphCast and 26\% for FuXi. For U850, the numbers are 33, 50, 11, 37 and 12\%. The members of the ensemble behave differently (\cref{fig:spectraens}) and remain close to ERA5 at these scales at all lead times, whereas the ensemble mean is smooth, as it should be.

At wavenumbers above about 80, close to the limit of our grid, the power of Z500 exceeds that of ERA5 in Stormer and U-Cast from day~1 and in Loocas at longer lead times. ERA5 has very little power at these scales, so even small grid-scale noise gives a large ratio.

The spectra have two sources. Those of Loocas, Stormer and U-Cast were computed on the 1.5$^\circ$ grid of WeatherBench. Those of FuXi, Pangu-Weather, GraphCast and IFS-HRES are published by WeatherBench~2 at higher resolution. We therefore divide each spectrum by that of ERA5 from the same source. The comparison is slightly unfavorable to Loocas and Stormer at the smallest scales, because their 1.4$^\circ$ data have less fine-scale power than ERA5 on the 1.5$^\circ$ grid even before any forecast is made.

\FloatBarrier
\subsection{Global maps}
\label{app:maps}
\begin{figure}[ht]
\centering
\includegraphics[width=\linewidth]{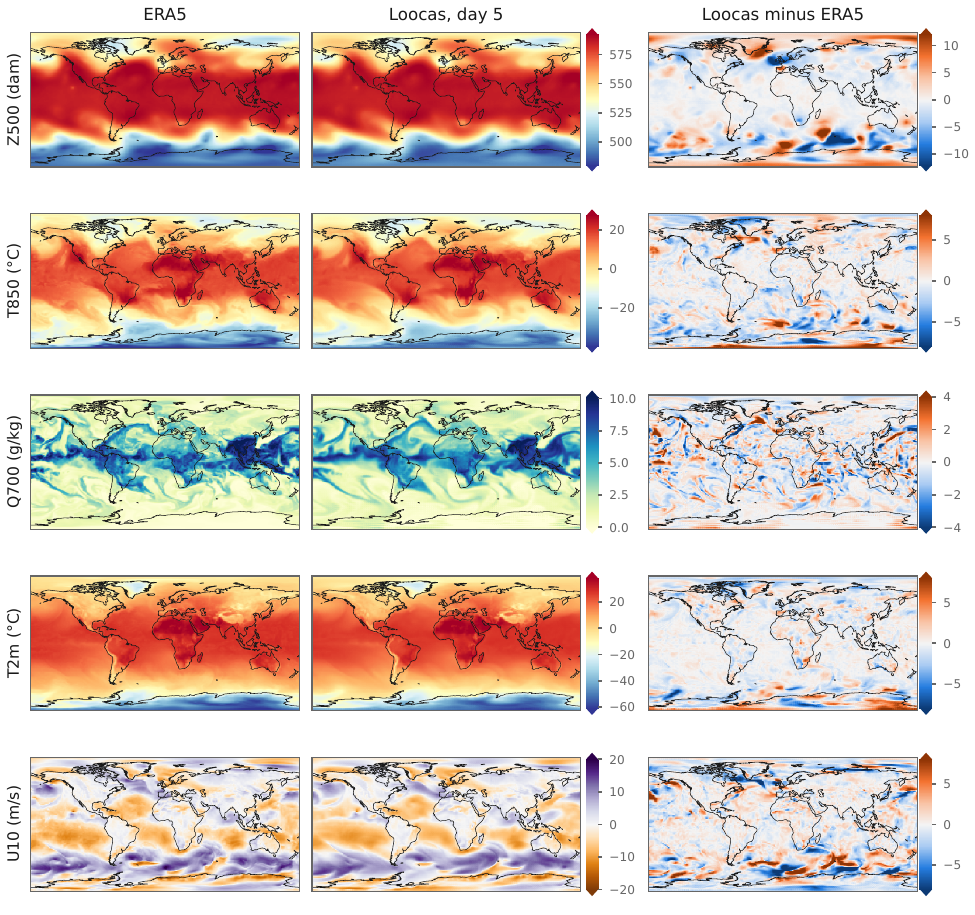}
\caption{Deterministic forecast of Loocas at day~5, started on 27~September 2020, 12\,UTC, compared with ERA5.}
\label{fig:mapssingle}
\end{figure}

\begin{figure}[ht]
\centering
\includegraphics[width=\linewidth]{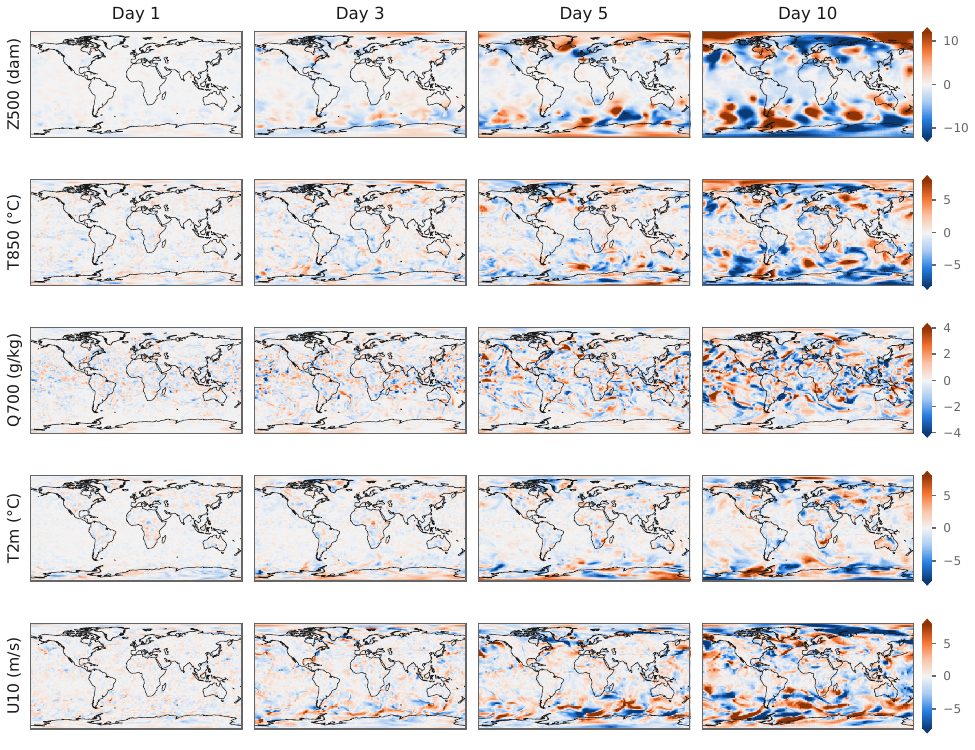}
\caption{Error (forecast minus ERA5) of the same deterministic forecast at four lead times.}
\label{fig:mapserror}
\end{figure}

\begin{figure}[ht]
\centering
\includegraphics[width=\linewidth]{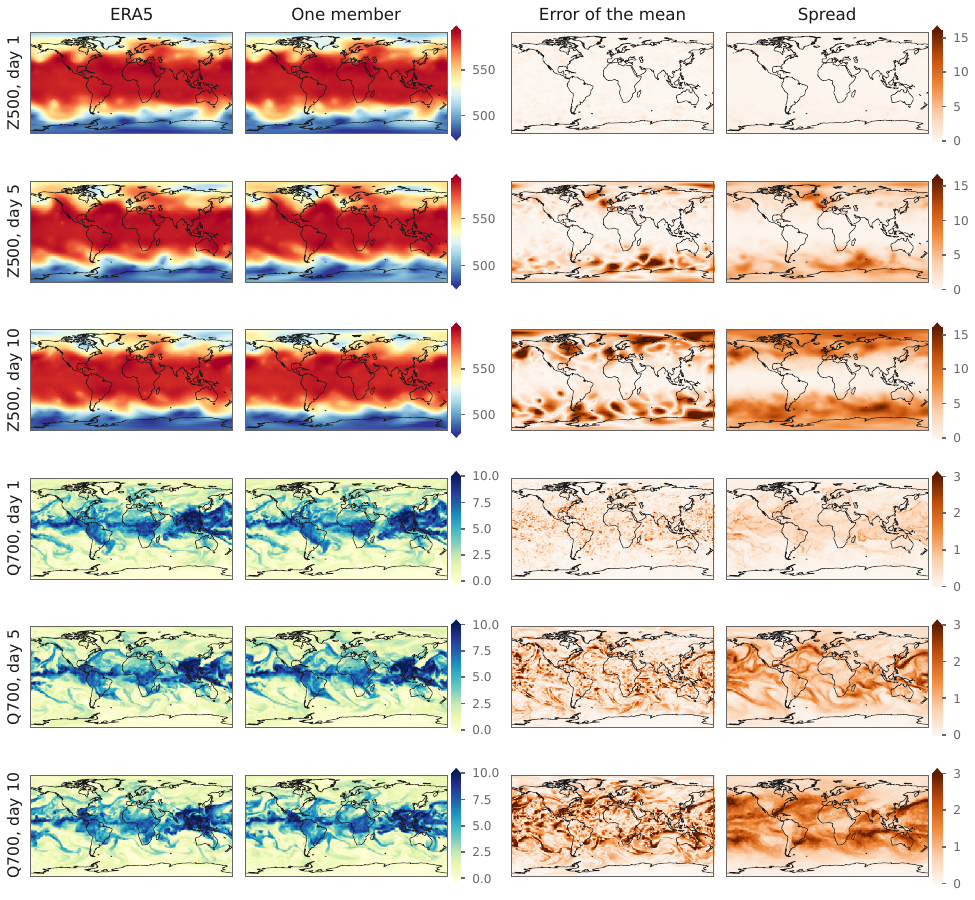}
\caption{Ensemble forecast from the same start. From left to right: ERA5, the first member, the absolute error of the ensemble mean, and the spread (standard deviation of 50 members). Z500 is in dam and Q700 in g/kg.}
\label{fig:mapsens}
\end{figure}

\Cref{fig:mapssingle,fig:mapserror,fig:mapsens} show the forecast started on 27~September 2020, 12\,UTC. We did not select it by eye: among the 732 starts of 2020, its RMSE of Z500 at day~5 is the closest to the median, so it represents a forecast of ordinary quality. The errors grow mainly in the storm tracks of both hemispheres and in the polar regions, and remain small in the tropics except for humidity. The spread of the ensemble is large in the same regions as the error of its mean.

\end{document}